\documentclass[manuscript,nonacm]{acmart}

\AtBeginDocument{%
  }

\usepackage{fancyvrb}
\usepackage{float}
\usepackage{xspace}
\usepackage{listings}
\usepackage{enumitem}
\usepackage{verbatim}
\usepackage{tabularx}
\usepackage{booktabs}
\usepackage{siunitx}
\usepackage{multirow}
\usepackage{rotating}
\usepackage{array}
\usepackage{caption}
\usepackage{amsmath}
\usepackage{makecell}
\usepackage{bigstrut}
\usepackage{titlesec}

\newcommand{\eg}{{\it e.g.,\ }}

\newcommand{\ie}{{\it i.e.,\ }}

\newcommand{\name}{\textit{MemoryMate}}

\titleformat{\section}
  {\normalfont\Large\bfseries}{\thesection}{1em}{\MakeUppercase}

\begin{document}
\title{MemoryMate: Exploring Conversational Guidance to Foster Photo-Based Memory Recall and Reflection}

\author{Yuheng Liu}
\authornote{These authors contributed equally to this research.}
\email{liuyh357@mail2.sysu.edu.cn}
\affiliation{%
  \institution{Sun Yat-sen University}
  \city{Zhuhai}
  \state{Guangdong}
  \country{China}
}

\author{Weining Chen}
\authornotemark[1]
\email{chenwn29@mail2.sysu.edu.cn}
\affiliation{%
  \institution{Sun Yat-sen University}
  \city{Zhuhai}
  \state{Guangdong}
  \country{China}
}

\author{Tong Sheng}
\authornotemark[1]
\email{shengt5@mail2.sysu.edu.cn}
\affiliation{%
  \institution{Sun Yat-sen University}
  \city{Zhuhai}
  \state{Guangdong}
  \country{China}
}

\author{Zhenhui Peng}
\authornote{Corresponding author.}
\email{zpengab@connect.ust.hk}
\affiliation{%
  \institution{Sun Yat-sen University}
  \city{Zhuhai}
  \state{Guangdong}
  \country{China}
}

\renewcommand{\shortauthors}{Liu et al.}

\begin{abstract}

Many people use photo collections to recall and reflect on personal events, a practice that can support emotional well-being. Conversational agents (CAs) can support this process via interactive guidance, yet little work has explored their design and user experience in photo-based memory recall and reflection. To fill this gap, we present MemoryMate, a non-clinical photo-recall and self-reflection tool that generates adaptive messages based on extracted photo information (\eg objects and location), pre-set conversational strategies, and dialogue history. In a between-subjects lab study ($N=30$) comparing the complete MemoryMate system with a simplified photo-chat baseline, both conditions showed lower short-term self-reported PSQ-20 scores after the session, with no significant between-group difference in change scores, while MemoryMate participants' written recall documents received higher scores on two reflection dimensions in exploratory item-level analyses. A seven-day field study ($N=12$) examined daily use and participant-reported experiences. We report interaction patterns from both studies and discuss design implications and risks for future photo-based memory recall tools, including memory distortion and privacy considerations.

\end{abstract}


\keywords{
Health - Wellbeing; Empirical study that tells us about how people use a system; Conversation Analysis; Field Study
}

\maketitle

\section{Introduction}
\label{sec:introduction}

Many people turn to their photo collections to recall past experiences \cite{Recall_by_photo_McGookin2019RevealIP, Recall_by_photo_Picture-Prompted_Reminiscence, Chronoscope, Tang2007MemoryKU}.
For instance, during a stressful exam period, university students might browse photos from a summer trip with friends to relax or from a successful exam preparation in the past to gain confidence.
Engaging in such photo-based memory recall could reduce stress \cite{Bryant2005UsingTP,Recall_stress_reduce_PursuingHappy,pinquart2007} and foster reflection \cite{CreteNishihata2012ReconstructingTP,Recall_personalgrowth_theMakingOfAutobiographical, Bluck2011},
helping individuals learn from past experiences and gain insights to prepare for future challenges \cite{Conway2009, Rubin2005}.

Existing photo management tools, such as smartphone albums, Google Photos, and iCloud Photos,
support memory recall with features like ``On this day of that year'', filters based on time, location, or person~\cite{Chronoscope, memorytracer2023, EMemoryMindBrain}, and personalized queries~\cite{omniquery2024}.
While these tools can help users find photos attached to certain events, they seldom go one step further to
guide active memory recall and reflection.

Guided memory recall and reflection can help people examine past experiences and consider alternative interpretations~\cite{CTP_CA, Fitzpatrick2017, Pillemer2003DirectiveFO, Philbin2005ReminiscenceTF}, a practice that prior work has linked to well-being~\cite{Hallford2024GuidedRO}.

This paper explores a non-clinical conversational tool for guiding photo-based memory recall and self-reflection.
CAs have been widely applied in the mental health domain, playing roles like therapists \cite{Fitzpatrick2017,Hiland2020HiCI}, supportive peers \cite{ComPeer}, and peers that require support \cite{CaringforVincent}.
Advances in large language models (LLMs) in recent years further make it convenient for ordinary people to talk to a CA when they feel stressed or encounter problems \cite{li4875898human,Lee2020DesigningAC,Song2024TheTC}.
However, little work has explored the design and user experience of CAs in supporting photo-based memory recall and reflection.

Different from previous CAs that mostly rely on textual and audio messages \cite{Souza2022DesignRF,Feine2019ATO}, the CAs in our scenario should take the photos as the main context
for guidance.
A recent work closely related to our scenario is MindTalker \cite{mindtalker}, which uses an LLM to pose questions, express feelings, or explore topics of interest about photos. Our contribution is not simply a change of target population. Rather, we explore a photo-reflection workflow for university students that combines an editable photo whiteboard, photo-derived recall cues, strategy-guided dialogue, inspiration prompts, and session summaries. We treat these elements as an integrated interaction design, not as independently validated mechanisms or wholly new psychological techniques.

Our research questions (RQs) are:

RQ1: How can CAs be designed to guide university students in photo-based memory recall and reflection?

RQ2: How do users' outcomes and experiences in photo-based memory recall and reflection differ between the complete \name{} system and a simplified photo-chat baseline?

RQ3: How do users interact with and perceive the complete system during daily photo-based memory recall and reflection?

We design and evaluate \name{}, a system that integrates uploaded photos and chat history to
conduct strategy-driven conversations for supporting memory recall and reflection.
To address RQ1, we first surveyed 51 university students to understand their photo-based recall practices (\eg frequency, spent time, challenges) and expectations for a potential CA (\eg its role, characteristics) that facilitates them in these practices.
Then, we developed an initial prototype as a web app, tested it with seven users, and refined it with their feedback.
The refined \name{} contains 1) a whiteboard that allows users to add, drag, tag, link, and group their photos as well as 2) a CA that conducts strategic conversations

to guide memory recall and reflection.

These strategies, grounded in prior research on reminiscence and emotional support ~\cite{Strategy_CA4Remin, liu-etal-2021-towards, li2023understanding, Fitzpatrick2017, CTP_CA}, include 1) \textbf{visual guidance} that asks about details in the photos, 2) \textbf{scene enrichment} that

reconstructs contexts to foster immersion,

3) \textbf{emotional support} that praises users' emotions and memories, and 4) \textbf{cognitive reframing} that encourages users to derive new perspectives from the memory.

We apply a Vision-LLM (Doubao-vision-pro-32k) to extract
time, location, scene, people, objects, activity, and emotion
from photos.
Such visual information, along with the conversation history and message examples of strategies, is fed into the LLM prompt template for generating strategic conversational guidance to foster memory recall and reflection.

To address RQ2, we conducted a between-subjects study with 30 high-stress university students in a controlled lab setting, comparing the complete \name{} system with a simplified photo-chat baseline that used a whiteboard and an LLM agent without the complete system's pre-defined strategies and features.

Results showed lower short-term self-reported PSQ-20 scores after the photo-based memory recall sessions in both conditions, with no significant between-group difference in change scores. In exploratory item-level analyses, written reflections with \name{} received higher scores on contextualization (linking photo and emotional responses) and on drawing conclusions from the memory.

The complete-system condition produced more dialogue turns than the simplified baseline; visual guidance (69.01\%) and scene enrichment (23.59\%) were the most frequently observed strategies in the complete-system dialogues.

Furthermore, \name{} users sought more support and guidance
from the CA
and engaged in more exploratory questioning.

To address RQ3, we deployed a mobile version of \name{} without the whiteboard in a seven-day field study with 12 participants. Participants mainly recalled memories related to daily activities and interpersonal relationships.

Participants reported a more positive emotional state after using \name{} in 34 of 64 interaction sessions (53.1\%).

Across field-study sessions coded as involving reflection, the coded cases involved photo metadata and contextual information, dialogue acts such as questioning, or user correction of system inaccuracies. Among the observed message-category sequences, scene-enrichment messages were followed by the highest rate of emotional expression (93\%); 31.5\% of these responses had negative or mixed valence. 
 In contrast, cognitive reframing was associated with the highest rate of coded reflection (34.3\%) and a predominance of positive outcomes (59.1\%).

Nevertheless, we observed issues of \name{} such as occasionally misunderstanding photos, a tendency to make arbitrary associations, and repetitive responses.

Our contributions are threefold:
(1) \textbf{Design and Implementation:} we present MemoryMate, a conversational agent that combines photo-derived visual descriptions with four strategy-oriented dialogue components (visual guidance, scene enrichment, emotional support, and cognitive reframing) designed for non-clinical photo recall and self-reflection;
(2) \textbf{Empirical Evaluation:} we contribute empirical observations from a between-subjects lab study ($N=30$) and a seven-day field study ($N=12$), reporting short-term self-reports, recall documents, interaction patterns, and participant accounts;
(3) \textbf{Design Implications:} we distill design implications for future photo-based conversational agents, including guidance on handling recognition errors and mitigating memory-distortion and privacy risks.

\section{Related Work}
\label{sec:related_work}

\subsection{Photo-Based Memory Recall and Reflection}
\label{sec:related_work-photo_based_memory_recall}

Memory recall involves both semantic memory (fact-based knowledge) and episodic memory (personal experiences tied to specific times, places, and emotions)~\cite{Conway2009, Rubin2005, Bluck2011, CreteNishihata2012ReconstructingTP}.
Episodic memory plays a critical role in shaping self-identity and supporting personal growth, as it captures the depth of lived experience, such as a first attempt or a meaningful birthday gift~\cite{EMemoryMindBrain}.
More broadly, the recall of episodic memory is often stimulated by sensory cues (\eg visual, olfactory, or auditory) that are linked to past experiences, with photos particularly effective at capturing the ``who, what, and when'' of autobiographical events~\cite{EMemoryMindBrain, Rubin2005}.

Previous work has shown that photos can elicit stronger emotional resonance and facilitate users' access to the details in their memories compared to non-visual prompts~\cite{Recall_by_photo_Picture-Prompted_Reminiscence, Bryant2005UsingTP}.

Photo-based reflection operates through the psychosocial mechanisms of metacognitive monitoring, cognitive reappraisal, the regulation of self-discrepancies, and the facilitation of intrinsic motivation in social contexts, shifting people from noticing to reinterpreting and transforming experience~\cite{Sengers2005, Baumer2015, Ryan2000SelfdeterminationTA}.

Critical reflection matters as
 it shapes how people perceive, interpret, and understand the implications of their actions ~\cite{Sengers2005}.
Such re-conceptualization is an important phase of cognitive behavioral therapy \cite{dobson2021handbook}, after psychological assessment and before further treatment. We cite this body of work only as a conceptual reference point; the tool studied in this paper is not a clinical intervention.
Specifically, photos can support the three dimensions of reflection (\ie \textit{breakdown}, \textit{inquiry}, and \textit{transformation}) indicated by \citet{Baumer2015}.
First, instances of reflection are often precipitated by various types of \textit{breakdowns}, and photos could record users' doubtful situations or moments like breakups or paper rejections \cite{Baumer2015}.
Second, photos can be used in the process of conscious, intentional \textit{inquiry}, as they are evidence of people's past experiences that they can review and reflect on \cite{Baumer2015}.
Many previous HCI studies have attempted to promote reflection based on inquiring into users' past experiences, \eg via journal entries \cite{pirzadeh2013personal} or conversations with family members \cite{prilla2012collaborative}, while our work does so via photo entries.
Third, by engaging in photo-based memory recall and reflection, \textit{transformation} could occur, \eg transforming understanding with envisioning alternatives of an event depicted in the photo \cite{Baumer2015}        . 

Given these connections, memory recall and reflection mediated by photos have been shown to reduce stress and promote well-being, especially in non-clinical settings like periods of everyday stress or life transitions~\cite{Recall_stress_reduce_PursuingHappy, pinquart2007}.
This effect is supported by Keyes's dual continuum model, which distinguishes psychological well-being from mental illness and highlights the value of non-clinical interventions, such as photo-driven reflection, in fostering emotional resilience and personal insight~\cite{Keyes2002TheMH, Lindley2012}.
Together, these findings provide a strong theoretical foundation for using photo-based recall to support self-reflection. This foundation is particularly relevant to the design of technological tools, including conversational agents~\cite{Conway2009, Rubin2005}.

\subsection{Digital Photo Management Tools}
\label{sec:related_work-digital_photo_management_tools}

There has been increasing interest in supporting people's everyday interactions with photo capture, storage, and revisiting~\cite{Broekhuijsen2017a, Broekhuijsen2017b}.
Traditional photo management tools, such as smartphone photo galleries, Google Photos, and iCloud Photos, support basic recall by organizing photos based on metadata like time and location \cite{Kirk2006}. These tools typically offer features like chronological browsing or simple clustering based on time and location, requiring users to actively browse through their collections \cite{Whittaker2010}.
Beyond browsing photos,
more advanced photo management tools have emerged to explore novel ways of interacting with personal photo archives.
For instance, Chronoscope introduces a timeline-based layout that leverages temporal metadata to structure photos chronologically, enabling users to navigate their archives through linear and non-linear temporal organizations \cite{Chronoscope}.
Omniquery utilizes vision large language models (LLMs) and YOLO to generate structured descriptions and semantics from images, supporting content-based semantic queries for photo retrieval \cite{omniquery2024}.
These previous tools facilitate users in photo retrieval and organization, which can present potentially memorable photos to users.
However, they offer little support for guided reflection or engagement with memories,
limiting their value in helping users gain further insights from those memories.
\name{} explores proactive guidance to engage users in photo-based memory recall and reflection, which can provide insights into complementing existing photo management tools for promoting users' well-being.

\subsection{Conversational Agents for Reflection and Mental Health}
\label{sec:related_work-conversational_agents}
Conversational agents (CAs) can potentially foster reflection and promote mental health by leveraging proactive guidance strategies~\cite{liu-etal-2021-towards, ComPeer, Chaves2021, Catal2020EmobookAM}. These agents can initiate conversations, pose reflective questions, or provide structured prompts to guide users, thereby enhancing engagement and supporting sense-making~\cite{ Chaves2018}. For instance, in mental health domains, CAs like Woebot use pre-set motivational messages and reminders to keep users engaged in therapeutic activities~\cite{Fitzpatrick2017}. However, the effectiveness of such proactive strategies is often limited by challenges in timing and relevance~\cite{Liao2016, Portela2017, Chan2020PromptoIR}.
Pre-set rules for initiating interactions can lead to untimely or irrelevant messages, which may disrupt the user experience and hinder sustained engagement~\cite{Chaves2021, Silvervarg2013}.
The core challenge lies in designing CAs that balance proactivity with contextual relevance to facilitate meaningful reflection without overwhelming users~\cite{Chaves2018, Liao2016}.

Related to memory recall and reflection support,
CAs have been used to facilitate technology-mediated reflection through diaries or daily recordings, improving psychological well-being by encouraging users to reflect on their experiences~\cite{Isaacs2013, lee2020hear}.
However, these systems primarily rely on text-based input, lacking multimodal capabilities to incorporate richer memory cues like photos.
In photo-based recall, prior work has explored CAs to facilitate memory reflection across various populations. Systems like MindTalker support dementia patients with therapist-co-designed, photo-driven reflection for social interaction~\cite{mindtalker}, while Memory Reviver proactively guides visually impaired users through hierarchical photo organization~\cite{memoryreviver2023}.
MindTalker employs therapist-informed, audio-based conversations to support reminiscence among people with early-stage dementia~\cite{mindtalker}; however, it treats photos as conversational triggers and does not report an editable representation of how the system describes a photo, or explicit selection among named dialogue strategies. Memory Reviver uses a ``Memory Tree'' and progressive scene descriptions to help people with visual impairment explore personal photo collections~\cite{memoryreviver2023}; however, its proactive guidance follows a predefined state machine over pre-extracted scene details and targets collection-level comprehension, whereas \name{} supports reflection on individual memories. Building on this direction, \name{} also grounds interaction in photos and chat, but explores photo-based self-reflection in non-clinical settings through locally extracted photo information and vision-language descriptions, editable photo descriptions and tags, and four named dialogue strategies selected from photo-derived information and conversational memory. This distinction concerns the intended use and interaction configuration rather than comparative effectiveness.
Similarly, multimedia applications like Emobook~\cite{Catal2020EmobookAM} have demonstrated the efficacy of digital life story books for reminiscence interventions. However, they are often tailored to specific people, thus struggling to evoke deep reflection due to rigid dialogue structures and limited adaptability to users' emotional states and conversational contexts.

\section{Design Process and Principles}
\label{sec:design_process_and_principles}

In this section, we outline the design process of \name{} for supporting photo-based recall and reflection for university students.
The studies were conducted in Chinese, with participants' quotes, LLM prompts, and example dialogues translated into English for this paper.

\subsection{Design Process}
\label{sec:design_process_and_principles-design_process}

\begin{table*}[h]
\centering
\caption{Survey questions and results on photo-based memory recall behaviors and user expectations for a conversational agent (CA). The unit of analysis was the respondent ($N=51$). Q1, Q7, and Q8 allowed multiple responses; Q2, Q3, Q5, and Q6 were single-choice questions. Percentages are rounded to one decimal place and may not sum to 100\% because of rounding.}
\label{tab:questionnaire_results}
\begin{tabular}{m{1cm} p{0.3cm} p{4.6cm} p{8.1cm}}
\toprule
Category & ID & Question & Results \\
\midrule
\multirow{4}{*}[-3em]{\makecell[l]{Photo-\\ based \\ Recall \\ Behavior}}
  & Q1 & How are photos typically used to trigger memories? & Random browsing: 26/51 (51.0\%), chronological viewing: 28/51 (54.9\%), filtering by events/locations: 14/51 (27.5\%), searching by emotions/themes: 13/51 (25.5\%) \\
  & Q2 & How frequently are memories recalled through photos? & Daily: 6/51 (11.8\%), weekly (1--3 times): 3/51 (5.9\%), monthly (1 time): 7/51 (13.7\%), monthly (2+): 5/51 (9.8\%), rarely: 30/51 (58.8\%) \\
  & Q3 & How much time is spent recalling memories through photos? & $<$15 min: 35/51 (68.6\%), 15--30 min: 8/51 (15.7\%), 30--60 min: 5/51 (9.8\%), $>$60 min: 3/51 (5.9\%)\\
  & Q4 & What are challenges in recalling memories through photos? & Open-ended; \eg ``lack of guidance,'' ``memory vagueness''  \\
\hline
\multirow{4}{*}[-3.5em]{\makecell[l]{CA \\ Roles \\ and \\ Duties}}
  & Q5 & To what extent is the past recalled under specific emotional states? & When feeling down: 18/51 (35.3\%), happy: 13/51 (25.5\%), neutral: 13/51 (25.5\%), rarely/never: 7/51 (13.7\%)\\
  & Q6 & To what extent is a conversational agent (CA) expected to understand emotions and support recall? & Very much: 13/51 (25.5\%), somewhat: 20/51 (39.2\%), neutral: 10/51 (19.6\%), not much/not at all: 8/51 (15.7\%)\\
  & Q7 & What roles are desired for a CA in recall? & Guide: 27/51 (52.9\%), emotional supporter: 26/51 (51.0\%), information provider: 28/51 (54.9\%), listener: 10/51 (19.6\%), other: 3/51 (5.9\%) \\
  & Q8 & What CA characteristics are most valued? & Comfort: 30/51 (58.8\%), critical thinking aid: 15/51 (29.4\%), customization: 23/51 (45.1\%), responsive: 29/51 (56.9\%), other: 3/51 (5.9\%) \\
\bottomrule
\end{tabular}
\end{table*}

We first surveyed 51 respondents recruited via social media posts at a local university to understand user practices, needs, and expectations for photo-based memory recall and reflections.
The questionnaire was structured into Photo-based Recall Behavior (Q1-Q4) and CA Roles and Expectations (Q5-Q8) (~\autoref{tab:questionnaire_results}).
Respondents most commonly view their photos chronologically to trigger memories (54.9\%, Q1) and engage in brief and sporadic recall sessions (58.8\% rarely, Q2; 68.6\% < 15 minutes, Q3).
Respondents noted a lack of guidance in recalling memories (Q4). Among the desired CA roles, 52.9\% selected Guide (Q7), while 58.8\% selected Comfort as a valued characteristic (Q8). In Q5, 35.3\% selected recalling the past when feeling down; in Q6, 64.7\% expected a CA very much or somewhat to understand emotions and support recall. These descriptive survey responses were used as formative input for varied photo cues, structured guidance, and a considerate interaction tone; they do not establish a stress-relief need or a later design effect. Leveraging this input, prior literature, and researcher design judgment, we developed an initial prototype of \name{} by integrating parsed photo data as JSON cards and a basic conversational framework to support photo-driven recall. Compared to its final version, this prototype mainly lacked the spatial flexibility for photo organization and used a card-based layout instead of the final whiteboard interface.

\begin{figure*}[htbp]
    \centering
    \includegraphics[width=0.85\textwidth]{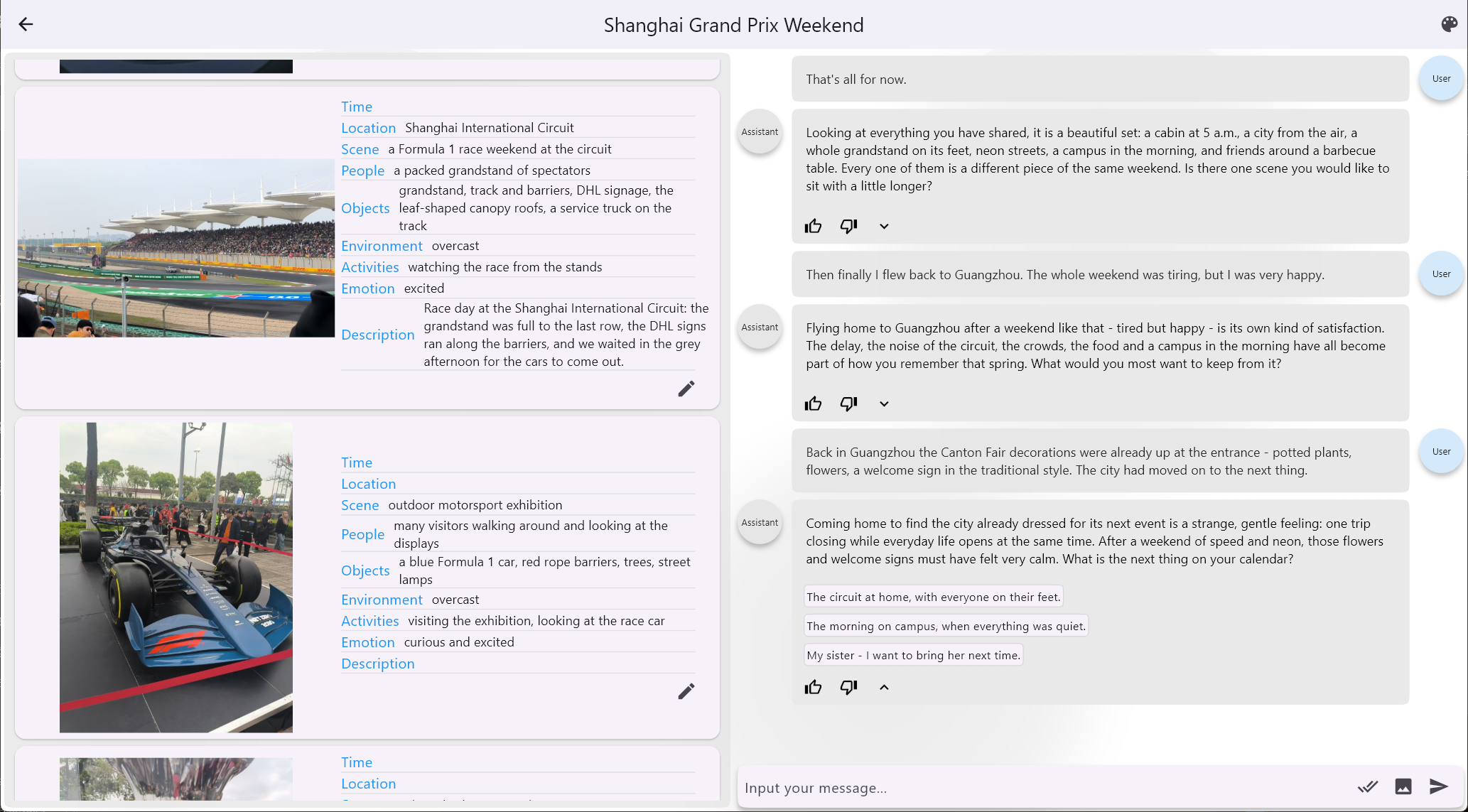}
    \caption{The card-based prototype evaluated in the pilot study. Each uploaded photo appeared as a card that listed its parsed attributes next to the image, and the cards were stacked in a fixed vertical list beside the chat area. The final system instead organizes photos on a draggable whiteboard and shows the parsed attributes in a shared image-analysis panel (Figure~\ref{fig:interface}).}
    \label{fig:pilot_prototype}
\end{figure*}

In that prototype, each uploaded photo appeared as a row-style card that listed its parsed attributes next to the image (time, location, scene, people, objects, environment, activity, emotion, and a short description), and the cards were stacked in a fixed vertical list beside the chat area (Figure~\ref{fig:pilot_prototype}). The final system replaces this list with a whiteboard on which photos can be dragged, grouped, tagged, and linked, and moves the parsed attributes into a shared image-analysis panel, so that users can author a thematic organization of their photos instead of reading a fixed per-photo card.

We then invited 7 university students (\textit{U1}-\textit{U7}, aged 20--23, 4 female and 3 male) to test \name{} with self-selected photos over one week. Users appreciated the card-based cues for aiding recall (\eg \textit{``Time prompts helped me remember detail''} (\textit{U6})), but 3/7 noted a lack of photo connections (\eg \textit{``It needs thematic links''} (\textit{U2})), prompting the shift to a whiteboard interface for more flexible organization. The CA's dialogues prompted requests for deeper questions (\eg \textit{``I'd prefer this deeper question''} (\textit{U7})), though 4/7 found responses perfunctory (\eg \textit{``Replies lack depth''} (\textit{U4})), suggesting the need for enhanced dialogue strategies. Participants also offered mixed experiential feedback, describing the system as a \textit{``safe space''} (\textit{U1}) while noting robotic tones (\eg \textit{``Not warm enough''} (\textit{U5})). We did not administer a stress measure in this pilot and therefore treat these comments as formative feedback rather than evidence of stress relief.
Each of the seven participants used the prototype with their own photos over one week and then took part in a short semi-structured interview about the card-based cues, photo organization, the dialogue, and the system's tone.
The Q4 open-ended responses and pilot-test feedback were analyzed using inductive thematic analysis~\cite{braun2006using}. Two authors independently coded the material, then met to compare and reconcile codes and generate themes. No inter-rater reliability statistic was calculated because the open-ended material was exploratory and limited in volume (51 brief survey responses and 7 pilot interview transcripts).
These insights prompted a new design iteration with the following design principles.

\subsection{Design Principles}
\label{sec:design_process_and_principles-design_principles}

Based on the findings and related HCI work on reflection, we derived three design principles (DPs) of \name{}.

\textbf{DP1: Enhance Photo Organization with Flexible and Thematic Structuring for Deeper Recall.}
The survey revealed that users predominantly rely on chronological browsing, an approach often insufficient for deeper engagement. Pilot testing further highlighted that the prototype's rigid card-based layout lacked thematic connections.
To address this, \name{} introduces an interactive whiteboard that allows users to freely drag, group, tag, and link photos, facilitating user-defined connections. The system also parses and visualizes multi-dimensional attributes (\eg time, location, scene, objects, mood) to enhance photo accessibility and recall relevance.

The parsed photo information is shown to both users and systems to initiate conversations, which could encourage users' conscious, intentional inquiry into their past experiences and promote reflection \cite{Baumer2015}. 

\textbf{DP2: Create a Warm, Empathetic, and Proactive Conversational Framework.}
Survey respondents valued a CA that could understand emotions and support recall (Q6), and some pilot participants found the prototype's responses emotionally distant. To support a considerate, non-clinical reflection experience, the CA uses a friendly and compassionate tone informed by literature on supportive conversational interactions~\cite{liu-etal-2021-towards, ComPeer, Fitzpatrick2017}. It can initiate contextual questions (\eg \textit{``What made this moment special?''}) and optional encouraging prompts based on photo content and the user's expressed context. These choices are design decisions informed by formative input and prior work; they are not intended to implement or evaluate a therapeutic intervention or stress-reduction mechanism.

These proactive questions could draw users' attention to potential breakdown moments of perplexity and doubt \cite{Baumer2015}, which provide opportunities for reflection. 

\textbf{DP3: Implement Structured, Strategy-Based Support for Photo Recall and Reflection.}
Pilot testing showed that while the CA sparked reflection, users sought richer prompts to enhance engagement.
\name{} should integrate a suite of structured mechanisms to support memory exploration. Diverse and evocative recall cues, such as temporal, spatial, or emotional anchors, can initiate engagement by drawing attention to salient photo attributes~\cite{RecallCues_InteractiveDevices, RecallCues_ROLEofAI}. A range of adaptive chat strategies, informed by conversational history and users' reflective states, should guide dialogue~\cite{RecallCues_ROLEofAI, ComPeer}. These include techniques that promote exploration, contextualization, and reinterpretation of memories. Inspiration prompts can further broaden insight (\eg \textit{``How does this connect to your goals?''}), while session summaries help consolidate reflections into meaningful takeaways.

These conversational strategies match two principles of reflective design raised by \citet{Sengers2005}, \ie supporting users in reflecting on their lives and supporting skepticism about and reinterpretation of its own working.
Specifically, the system uses questions and prompts informed by cognitive reappraisal and reflection literature~\cite{dobson2021handbook, Baumer2015} to invite users to consider alternative perspectives on a memory. This non-clinical design inspiration does not implement or evaluate cognitive behavioral therapy.

\section{Interface and Implementation of \name{}}
\label{sec:interface_and_implementation_of_MM}

In this section, we present the design and implementation of \name{}, starting with a user scenario that walks through the system, followed by details on its implementation.

\subsection{User Scenario and Interface}
\label{sec:interface_and_implementation_of_MM-user_scenario_and_interface}

\begin{figure*}[htbp]
    \centering
    \includegraphics[width=1.0\textwidth]{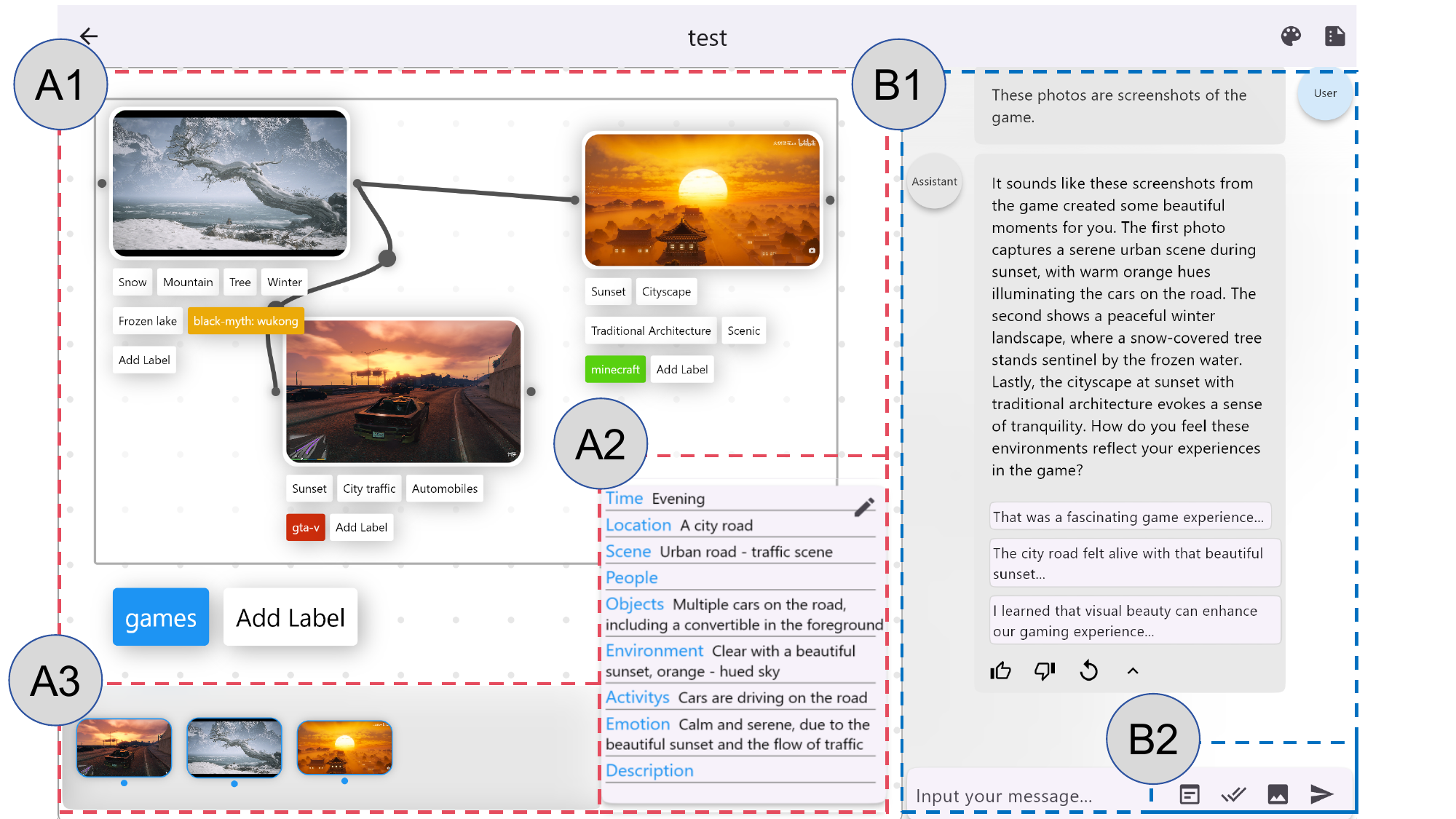}
    \caption{User Interface of \name{} showing the whiteboard area (left) with photo organization (A1), image analysis panel (A2), and photo selection (A3), and the chat area (right) with dialogue display (B1) and control panel (B2). The buttons in the control panel (B2) are, from left to right: Generate Cues, Summarize, Upload Photo, and Send Message.}
    \label{fig:interface}
\end{figure*}

After a stressful week, Carl, a university student seeking emotional support, launches \name{} (Figure~\ref{fig:interface}) on his computer.
He first sees \name{}'s greeting in the chat window (B1) that encourages uploading photos to initiate conversation: \textit{``Hi! I'm \name{}, your memory assistant, designed to help you relive meaningful moments. Could you upload a photo from a memorable travel destination that sparks joy, such as a trip you'll never forget?'' }

Carl then clicks the ``Upload Photo'' button (at B2) and uploads a photo from a trip to an island,
which is displayed in the whiteboard (A1). 
The analysis panel (A2) shows key information of this
photo, including time,
location,
scene (\textit{``Group of people taking a selfie''}), objects (\textit{``Rocks''}), environment (\textit{``Cloudy with waves crashing''}), mood (\textit{``Relaxed''}), and a short description: \textit{``A cloudy day with waves crashing against rocks, where a group of people took a selfie, in a cool and windy setting.'' }
Carl can edit or add tags like \textit{``Beach Trip''}, aligning with DP1 to support flexible memory organization.
Reflecting on the displayed details, Carl then shares with the CA: \textit{``It was a group of friends on a weekend trip after midterms, but the weather was cloudy, so we missed the sunset, which made the trip incomplete.''}

To keep the image analysis panel clear, user messages are not used to update tags; they solely feed into the contexts for \name{}'s responses.

\name{} responds \textit{``That sounds joyful despite the weather! What made the afternoon special?''} and provides three
inspiration prompts (\textit{``That was a meaningful moment on the beach...'', `` I felt so calm standing there and feeling the wave...'', ``I realize now how much I needed that quiet...''}).
Carl can click

one, edit it, and continue the conversation.

Next, Carl uploads another photo of an ancient town, drags it onto the whiteboard, and links it to the first photo with lines or groups them in boxes.
Recognizing it as a nearby location from the same day, \name{} prompts: \textit{``Did you visit this ancient town right after the beach? How did your feelings differ between the two places?''} followed by three new inspiration prompts to guide reflection.
When ready to end, Carl clicks the ``Summarize'' button (at B2), and \name{} generates:\textit{ ``Your adventure was special! From the beach selfie with friends to the serene ancient town, each moment shines with connection and solitude to cherish forever!''}
This summary ties together his reflections, offering a cohesive closure to his recall experience.

\subsection{Implementation of \name{}}
\label{sec:interface_and_implementation_of_MM-implementation_of_MM}

\begin{figure*}[htbp]
    \centering
    \vspace{-6pt}
\includegraphics[width=0.9\textwidth]{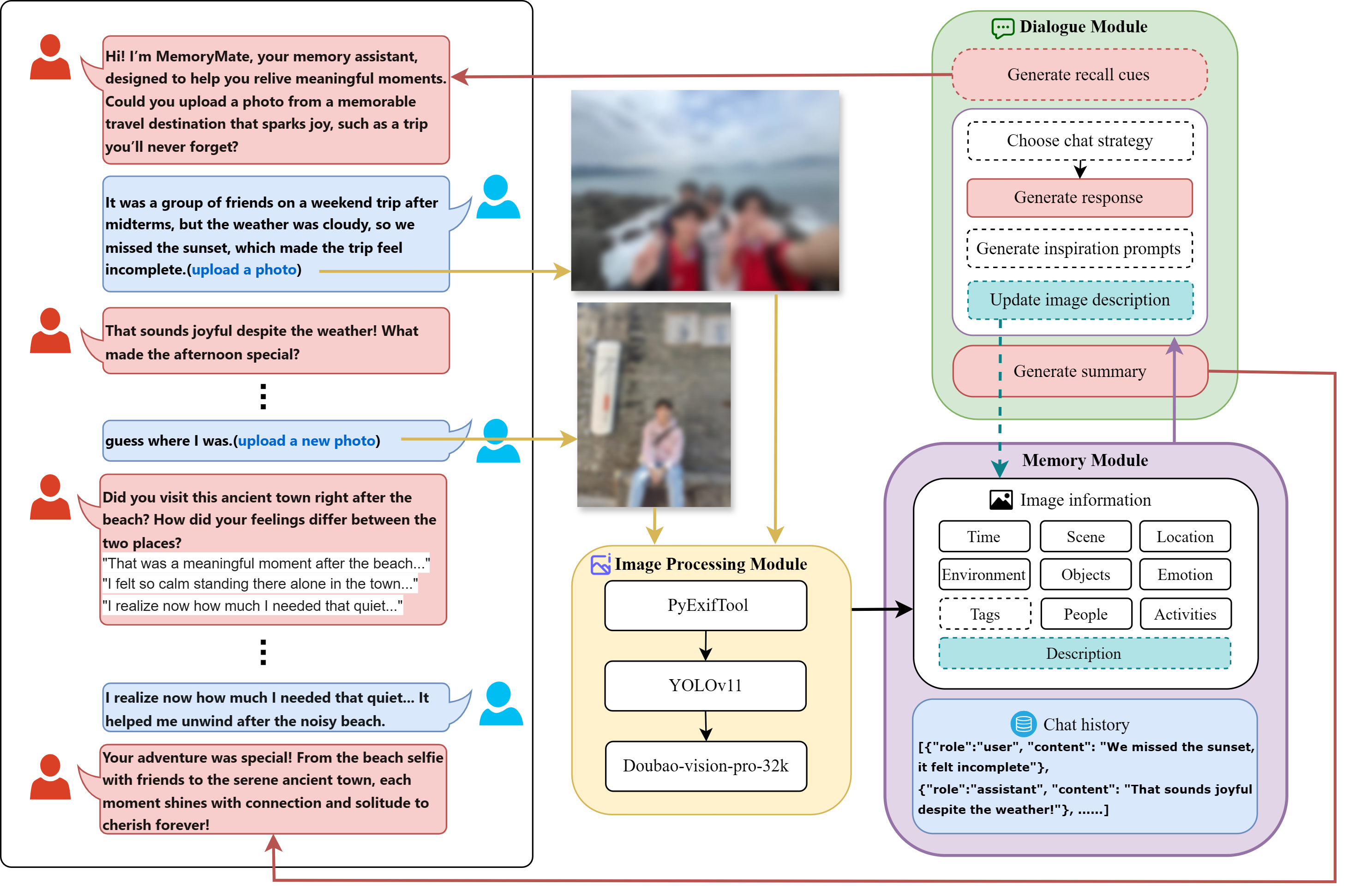}
\vspace{-6pt}
    \caption{
    System Architecture of \name{}, illustrating the collaborative workflow of
    the Image Processing Module, Memory Module and Dialogue Module.
    The dashed line indicates capabilities absent in the baseline tool.
    }
    \vspace{-6pt}
    \label{fig:system}
\end{figure*}

\subsubsection{Image Processing Module}
\label{sec:interface_and_implementation_of_MM-impl-image_processing_module}

This module handles photo upload and analysis through a multi-step process. First, metadata (\eg time, location) is extracted using PyExifTool v0.5.6\footnote{\url{https://pypi.org/project/PyExifTool/}}.

Second, we run YOLOv11\footnote{\url{https://github.com/ultralytics/ultralytics}} locally on a laptop, processing each image within 50--100 milliseconds to identify its physical elements.
Third, a Vision-LLM (Doubao-vision-pro-32k)\footnote{\url{https://www.volcengine.com/}} generates a structured description capturing scene-level and emotional cues.

 The full prompt template is detailed in the appendix ~\ref{appendix:prompt_template}.

\subsubsection{Memory Module}
\label{sec:interface_and_implementation_of_MM-impl-memory_module}

 The Memory Module stores images in JSON format (\texttt{Time}, \texttt{Location}, \texttt{Scene}, \texttt{People}, \texttt{Objects}, \texttt{Environment}, \texttt{Activities}, \texttt{Emotion}, and \texttt{Tags}, in Appendix~\ref{appendix:prompt_template}) and conversational records as message pairs (\eg [\{``role'': ``user'', ``content'': ``We missed the sunset, it felt incomplete''\}, \{``role'': ``assistant'', ``content'': ``That sounds joyful despite the weather!''\}]).
 Users can edit image descriptions directly via the whiteboard panel (\eg adding ``Beach Trip after midterms'' to \texttt{user\_edit}). Additionally, during chats, the Dialogue Module triggers updates when new details emerge---\eg ``Updated Image Description'': [``A cloudy day with waves crashing, missed the sunset, group selfie''] after Carl's input.
We use two types of memory inspired by prior work on generative agents~\cite{park2023generative, ComPeer}.

The short-term memory stores the latest 64k tokens of messages and relevant JSON data for immediate use in response generation~\cite{zhang2024llmshortmem}, while older content is embedded via \texttt{text-embedding-ada-002}\footnote{\url{https://platform.openai.com/docs/guides/embeddings}} and moved to long-term memory.

\subsubsection{Dialogue Module}
\label{sec:interface_and_implementation_of_MM-impl-dialogue_module}
Powered by GPT-4o, this module facilitates interactive recall and reflection by generating strategy-driven cues, inspirational prompts, and summaries in a warm, empathetic, and proactive tone (DP 2\&3).

\begin{table*}[h]
\centering
\caption{Examples of recall cues for the Guidance Module, informed by prior work~\cite{RecallCues_MemoryCues, RecallCues_ROLEofAI} and survey findings}
\label{tab:recall_cues_examples}
\begin{tabular}{p{5cm} p{9cm}}
\toprule
Cue Type & Example \\
\midrule
Specific Season or Holiday & Do you recall a special moment from last winter? \\
Specific Location & Do you have a photo from a memorable travel destination? \\
Significant Person or Object & Have you ever received a special gift or card? \\
Moment of Joy or Emotion & Was there an experience that brought you particular joy or moved you? \\
Life Turning Point & Have you had an experience that changed how you view life? \\
Special Event & Did you ever attend a memorable gathering or event? \\
Unique User Experience & Is there a photo that recalls a special scene for you? \\
\bottomrule
\end{tabular}
\end{table*}

\textit{\textbf{Recall Cues.}}

Cues are provided by the CA at the start or when users click ``Generate Cues'' (Figure~\ref{fig:interface}, B2), based on dialogue history and uploaded images, to encourage photo uploads without affecting ongoing chats.
The cue pool (\autoref{tab:recall_cues_examples}) is informed by prior work~\cite{RecallCues_MemoryCues, RecallCues_ROLEofAI} and our survey to ensure relevance.

\textit{\textbf{Chat Strategies.}}

This component takes the selected image's JSON data and the full chat history from the Memory Module as input.
It uses four core strategies to build dialogue, ensuring context-aware and emotionally supportive interactions in Table~\ref{tab:dialogue_strategies}.
These strategies are based on prior research about reminiscence, critical thinking, and emotional support in dialogue systems
~\cite{ lee2020hear, lee2021restatement, liu-etal-2021-towards, cheng2022improving}. Specifically, \textbf{visual guidance} centers on \texttt{objects, people}, directing attention to salient objects to encourage detailed recall.
\textbf{Scene enrichment} emphasizes the \texttt{time, location, scene, environment, activity} to reconstruct contexts and stimulate situational associations.
\textbf{Emotional support} focuses on the \texttt{activities and emotion} from the image or the user, building emotional connection through empathy.
Lastly, \textbf{cognitive reframing} encourages alternative interpretations of events, helping users gain new perspectives on their memories.

To ease the user's descriptive load and give practical recall prompts, MemoryMate first presents information detected from images, instead of asking users to provide all details.
This system-led design aligns with our survey (\autoref{sec:design_process_and_principles-design_process}, Q7): 54.9\% wanted the CA to provide information, and 19.6\% wanted it to primarily listen.

\begin{table*}[h]
\centering
\caption{Support strategies of the Dialogue Module. These illustrative multi-turn dialogue examples demonstrate how responses can combine photo analysis with user-provided context from preceding turns; for brevity, the table displays only the focal user turn.}
\label{tab:dialogue_strategies}
\begin{tabular}{p{1.3cm} p{5cm} p{8cm}}
\toprule
Strategy & Description & Example \\
\midrule
Visual Guidance\newline \cite{li2023understanding} & Uses a curious, analytical tone to center on \texttt{objects} and \texttt{people}, directing attention to salient visual elements through questions for clarification and analysis, encouraging detailed recall & \parbox[t]{8cm}{\textbf{User}: "This is a sunset photo I took in Dunhuang." \newline \textbf{System}: "The sunset in the photo turns the dunes golden, with the camel caravan's shadows stretching long. What do you remember about the people or the journey that day?"} \\
\midrule
Scene \newline Enrichment\newline \cite{lee2020hear, lee2021restatement} & Uses narrative prompts to invite attention to \texttt{time}, \texttt{location}, \texttt{scene}, \texttt{environment}, and \texttt{activity} when such information is available from photo analysis or user-provided context & \parbox[t]{8cm}{\textbf{User}: "This is a photo of me and my grandma in front of the old house." \newline \textbf{System}: "The old house and the two of you in front of it bring back the setting you mentioned earlier. What do you remember about that place, or about what you and your grandma were doing that day?"} \\
\midrule
Emotional Support\newline \cite{liu-etal-2021-towards, highlen1977effect} & Delivers warm, affirming responses focusing on \texttt{activities} and \texttt{emotion} conveyed by the image or expressed by the user, offering companionship through empathy to strengthen emotional connection & \parbox[t]{8cm}{\textbf{User}: "This is the first mountain-climbing photo after my surgery recovery." \newline \textbf{System}: "Being able to stand on the mountaintop again and feel the breeze---every pixel in this photo seems to tell the story of your courage."} \\
\midrule
Cognitive Reframing\newline \cite{cheng2022improving} & Uses an inspiring tone with gentle suggestions or questions to encourage alternative interpretations of events, leveraging memory data to help users gain new perspectives on their memories & \parbox[t]{8cm}{\textbf{User}: "After my business failed, I deleted all the related photos." \newline \textbf{System}: "If you were to look at those photos again now, what might you notice that you overlooked back then? What would you want to tell the person you were at that time?"} \\
\bottomrule
\end{tabular}
\end{table*}

\textit{\textbf{Inspiration Prompts.}}
After applying the above strategies to generate tailored responses, \name{} also generates inspiration prompts to enrich users' perspectives and strengthen their connection to memories.
These lines include a general prompt (\eg \textit{``That was a peaceful part of the trip...''}), a detail-oriented prompt (\eg \textit{``I remember the old wooden signs on the buildings...''}), and a life-link prompt (\eg \textit{``The details made me appreciate the history...''}).

\textit{\textbf{Output Format.}}

The Dialogue Module outputs responses in a structured JSON format for each chat round. This format contains four components: the adopted strategy, the generated response, an updated image description (if applicable), and three inspiration prompts.

For example, a typical output for the \textit{visual guidance} strategy would be: \texttt{\{``Adopted Strategy'': ``visual guidance'', ``Response'': ``Your \{location\} photo from \{time\} shows you standing in a quiet street with \{objects\}, under a cloudy sky. Can you still picture the details of those \{objects\}---like their texture or features? What caught your eye most in that moment?'', ``Updated Image Description'': [``''], ``Inspiration Prompt'': [``That was a peaceful part of the trip...'', ``I remember the old wooden signs on the buildings...'', ``The details made me appreciate the history...'']\}}. This structured output allows for flexible post-processing and seamless integration with downstream modules.

\textit{\textbf{Summary.}}

Memories are strengthened through summarization\cite{Reconstruction_2022}.
Our summary function generates a concise, warm recap (typically 50-100 words), providing emotional closure and consolidating key insights,
as shown in the example from Carl's adventure scenario.

\section{User Study}
\label{sec:user_study}
This between-subjects user study compares the complete \name{} system with a simplified photo-chat baseline on participants' short-term self-reported stress, recall documents, perceptions, and interaction patterns.

\subsection{Baseline}
\label{sec:user_study-baseline}
To compare the complete \name{} system with a simplified photo-chat baseline, we designed a baseline tool that retained the Image Processing Module and Memory Module but omitted the Dialogue Module (see \autoref{sec:interface_and_implementation_of_MM}).
Unlike \name{}, which uses the Dialogue Module to integrate strategies (\eg scene enrichment and emotional support) and provides cues, inspiration prompts, and session summaries (DP3), the baseline uses a straightforward prompt with the general-purpose GPT-4o model to generate responses.
 The prompt reads: \textit{``You will act as a compassionate companion, helping the user recall past experiences through photos and providing emotional support. Generate natural and warm responses, and conclude by guiding the user to continue exploring based on the photos and chat history.
 ''}
  
  For the interface, the baseline only lacks the image analysis panel (A2) showing photo data. It otherwise uses the same whiteboard-style photo layout as MemoryMate.
Importantly, the baseline was also designed to meet the user needs in DP1 and DP2, making it a novel and meaningful comparison point.
This setup compares the overall user experience of the complete system with that of a simplified photo-chat baseline. Because the conditions differ in several bundled features, it does not isolate the independent effects of individual strategies or features.

\subsection{Participants}
\label{sec:user_study-participants}

We recruited 30 participants (18 males, 12 females, aged 19-24; 13 via recruitment posts and 17 through word of mouth) in a local university.

We conducted an a priori power analysis using G*Power to inform the target sample size. For the Mann-Whitney U tests comparing two groups, we assumed a large effect size (d = 1.0, \ie a mean difference of 1 with an SD of 1), a power of 0.8, and a significance level ($\alpha$) of 0.05. We note that this large-effect assumption was an optimistic estimate informed by exploratory pilot feedback; the study was not powered to detect smaller effects.

Participants were required to have a Perceived Stress Scale-10 (PSS-10)~\cite{cohen1983perceived} score greater than 19, indicating elevated stress levels~\cite{ComPeer}. This screening criterion was used to recruit a sample for whom photo-based recall might be relevant; the study was not designed as a stress-reduction intervention.

PSS-10 scores were used as a screening tool for initial recruitment, but were not used in subsequent analyses.
Participants came from diverse majors, including computer science, psychology, international politics, and civil engineering.

All participants were native speakers of Chinese, the language used by \name{} in the design and development process.
 Although only two participants had prior experience recalling memories with GPT based on photos, 22 had recalled memories by browsing their phone photo albums. After signing informed consent, they were randomly assigned to two groups.
 The \name{} group consisted of 8 males and 7 females (mean age: 20.87, SD: 1.25; mean PSS-10: 22.92, SD: 3.86), and the baseline group of 10 males and 5 females (mean age: 20.80, SD: 1.20; mean PSS-10: 22.64, SD: 4.20).

\subsection{Measurements}
\label{sec:user_study-measurements}

To assess the outcomes of memory recall, we measured two key aspects: participants' perceived stress levels and the depth and quality of their recall and reflection.
\textbf{Perceived Stress.} We administered the 20-item Perceived Stress Questionnaire (PSQ-20, score range 20--80)~\cite{levenstein1993perceived} to assess perceived stress before and after the session.
Inspired by~\cite{dontpanic}, we
asked participants to base their answers
on the experiment timeframe, not the past four weeks.

\textbf{Recall Depth and Reflection.}

Instead of using self-reported items like the Self-Reflection and Insight Scale \cite{self-reflection-scale}, we measured recall depth and reflection via a third-party's view on the participants' task outcome, which can be customized based on our study context and goal.
Specifically, we collected a 10-minute written recall document after each condition, coded for themes related to reflection depth (\eg \textit{``new insights gained,'' ``details analyzed''}).

Since no established rating scheme fit such documents, we adapted metrics on critical thinking.
This adaptation is grounded in the close relationship between critical thinking and reflection, as both involve examining experiences for insights.
Reflection brings unconscious aspects to awareness, facilitating critical thinking's analytical and inferential steps~\cite{Ash2009GeneratingDA}.

We referred to the paper's definition of reflection,  ``bringing unconscious aspects of experience to conscious awareness, thereby making them available for conscious choice''~\cite{Sengers2005}, and adapted the critical thinking metrics from Facione~\cite{Facione1990CriticalTA} to our photo-based memory tasks.
Consequently, we evaluated four dimensions---Analysis, Inference, Explanation, and Overall~\cite{Facione1990CriticalTA,critrainer}---to assess the depth and quality of participants' reflections, as detailed in Table~\ref{tab:recall_metrics}.

Two authors scored each dimension on a 1-to-5 scale (see \autoref{sec:appendix_rubric} for the detailed scoring rubric and examples).

\begin{table*}[tb]
  \caption{Dimensions, Original Definitions from Critical Thinking, and their Connection to Reflection for Evaluating Recall Depth.}
  \label{tab:recall_metrics}
  \small
  \begin{tabularx}{\textwidth}{@{}
      >{\raggedright\arraybackslash}p{1.3cm}
      >{\raggedright\arraybackslash}X
      >{\raggedright\arraybackslash}X
      >{\raggedright\arraybackslash}X @{}}
    \toprule
    \textbf{Dimension} &
    \textbf{Original Definition of CT} \newline (Facione~\cite{Facione1990CriticalTA}) &
    \textbf{Connection to Reflection} \newline (Synergy with Sengers~\cite{Sengers2005}) &
    \textbf{Definition in \name{}} \newline (Adapted for Photo-Driven Recall) \\
    \midrule

    Analysis\newline \cite{CT1989} &
    To identify the intended and actual inferential relationships among statements, questions, concepts, or descriptions. &
    \textbf{From Personal to Analytical:} Moving from a personal recollection to an analytical identification of specific details (unconscious aspects). &
    \textbf{Details memories} by identifying specific photo elements (\eg people, objects) and establishing their role in the event. \\
    \addlinespace

    Inference \newline \cite{CT1989} &
    To identify and secure elements needed to draw reasonable conclusions; to form conjectures and hypotheses. &
    \textbf{Deriving Conscious Choices:} Using critical reasoning to extract new meanings or emotional conclusions from the identified details. &
    \textbf{Includes conclusions}, like how the event affects emotions or new perspectives derived from photo cues. \\
    \addlinespace

    Explanation \newline \cite{CT1989,critrainer} &
    To state the results of one's reasoning; to justify that reasoning in terms of evidential, conceptual, methodological, or contextual considerations. &
    \textbf{Articulating the Process:} Logically narrating the link between the visual evidence (unconscious) and the internal insight (conscious). &
    \textbf{Clearly and logically links} photo context to emotional responses in a systematic narrative. \\
    \addlinespace

    Overall \newline \cite{critrainer} &
    (Holistic assessment of the quality of thinking) &
    \textbf{Holistic Integration:} The blend of personal reflection and analytical thinking that forms a cohesive memory. &
    \textbf{Captures memory depth} and emotional impact, cohesively integrating details and emotions into an impactful whole. \\

    \bottomrule
  \end{tabularx}
\end{table*}

\textbf{Engagement and Workload.}
Perceived engagement was assessed using six questions adapted from~\cite{engagement_flow1990, engagement_2018} (\eg Concentration: \textit{``I was fully absorbed in the task with high focus''}, Sense of Ecstasy:\textit{ ``I felt joyful during the process''}, Doability:\textit{ ``My skills matched well with the task requirements''}). Each item was scored from 1 to 5, with higher scores indicating stronger engagement. We also assessed perceived task workload using the NASA Task Load Index adapted from~\cite{Hart1988Development} (\eg Mental Demand: ``How mentally demanding was the task?'', Physical Demand: ``How physically demanding was the task?'', Temporal Demand: ``How hurried or rushed was the pace of the task?''). Each dimension was rated from 1 to 7, where higher Demand scores reflect greater resource needs, higher Frustration indicates increased difficulty, and higher Performance denotes better task execution.

\textbf{Perception and Interaction Pattern.}
Technological acceptance was evaluated post-condition with three dimensions adapted from~\cite{CReBot, tools_per1} (Usefulness: ``I found the tool very useful in my recall and reflection process'', Easy to Use: ``I could interact with it flexibly'', and Intention to Use: ``I intend to be a loyal user of the system for photo-based recall'').

Furthermore, we logged the conversations with participants' consent to analyze interaction patterns.

\subsection{Procedure}
\label{sec:user_study-procedure}

Each participant completed a single 60-minute session. The session started with an orientation to the assigned tool (MemoryMate or baseline) and study objectives, after which participants filled out the PSQ-20 questionnaire.
Next, participants had 5 minutes to familiarize themselves with the system interface.
During the main experimental phase, participants used the assigned system for 25-30 minutes, engaging in conversation with the CA while gradually uploading and organizing photos on the whiteboard.
Following this interaction, participants spent 10 minutes writing down
their memory recall and reflection.
In the post-experiment phase, participants completed the PSQ-20, NASA-TLX, Engagement, and Tool Perception questionnaires.
Finally, a 10-minute semi-structured interview asked about participants'
overall experience during the recall session, their perceptions of each feature, how the system
facilitated their memory recall and reflection, and their suggestions for improvement.

\textbf{Ethics and data handling.} Local regulations did not require a formal ethics review for these non-clinical studies. All participants provided informed consent after being briefed on the study purpose and the data-handling procedures. Photos, chat logs, interview transcripts, and written recall documents were stored locally and accessible only through the researchers' password-protected accounts; photos and chat logs were anonymized for analysis and scheduled for deletion six months after collection. Given the sensitivity of memory recall, we provided contact information for university mental health services.

\subsection{Data Analysis}
\label{sec:user_study-analysis}

We confirmed data non-normality via Shapiro-Wilk tests and used non-parametric tests.
Unless otherwise stated, analyses of PSQ-20, recall depth, engagement, workload, acceptance, and dialogue turns used participants as the unit of analysis (15 participants per condition). Recall-depth analyses used one written recall document per participant (30 documents in total), whereas strategy and response-category distributions used messages as descriptive units.

We used three distinct qualitative procedures. For interview responses and open-ended questionnaire comments, we conducted an inductive thematic analysis~\cite{braun2006using}: two authors independently coded this material and met to compare codes and agree on themes, and, because the material was exploratory and limited in volume, we did not compute an inter-rater statistic. Dialogue messages were not analyzed inductively; two authors coded them deductively with a three-dimensional codebook adopted from prior work, and the recall documents were scored with the recall-depth scoring rubric, all three as described below.

\textbf{Perceived Stress.}

We applied the Mann-Whitney U test (hereinafter referred to as MWU tests) to calculated change scores (post - pre) to compare the two conditions (\name{} vs. baseline).

\textbf{Recall Depth and Reflection.}
Two authors scored each document using the recall-depth scoring rubric, with intercoder reliability assessed using ICC~\cite{KOO2016Guideline} (ICC = 0.82, 0.75, 0.73, 0.83 for Analysis, Inference, Explanation, and Overall, respectively). Differences between \name{} and baseline were assessed using MWU tests.
We did not normalize the number of uploaded photos, as we treat the conversations about all uploaded photos as a study session and more photos do not necessarily mean more interactions with the system.
Spearman tests confirmed weak correlations between photo counts and four reflection depth metrics ($\rho = 0.06, 0.01, -0.01, 0.03$, respectively).

\textbf{Perception and Interaction.}

Tool perception was assessed using MWU tests,
and we analyzed dialogue data from both conditions, examining dialogue turns,
strategy frequency
(\eg emotional support, scene enrichment), and the average response length (in words) for each strategy in \name{}.
We evaluated differences in dialogue turns using MWU tests, and response lengths were compared using the Kruskal--Wallis H test (p < 0.05), followed by MWU tests for pairwise comparisons.
We categorized dialogue along three dimensions using the same three-dimensional codebook~\cite{Recall_by_photo_Picture-Prompted_Reminiscence, ComPeer, Fitzpatrick2017, CReBot, ServiceRobot}: Content \& Intent (Memory Content \& Sharing, Emotional Expression, Reflection, Seeking Support \& Guidance; ICC = 0.72, 0.70, 0.77, 0.78), Emotional Tone (Positive, Negative, Neutral, Mixed; ICC = 0.79, 0.82, 0.73, 0.78), and Interaction Behavior (Narration, Questioning, Direct Response to CA, Divergence; ICC = 0.74, 0.71, 0.76, 0.79).

\section{Result of User Study}
\label{sec:result_of_user_study}

\subsection{Recall Outcomes}
\label{sec:result_of_user_study-recall_outcomes}

\begin{table*}[h]
\centering
\caption{PSQ-20 measured perceived stress levels of the \name{} group and the baseline group.  Within-group differences were analyzed via the Wilcoxon Signed-Rank Test, and between-group differences in change scores were analyzed via the MWU Test. The unit of analysis was the participant ($n=15$ per group). (**$p < 0.01$, *$p < 0.05$, +$p < 0.1$)}
\label{tab:rq1}
\begin{tabular}{lcccc}
\toprule
\textbf{Group} & \textbf{\begin{tabular}[c]{@{}c@{}}Pre-Session\\ Mean (S.D)\end{tabular}} & \textbf{\begin{tabular}[c]{@{}c@{}}Post-Session\\ Mean (S.D)\end{tabular}} & \textbf{\begin{tabular}[c]{@{}c@{}}Wilcoxon\\ (Pre vs. Post)\end{tabular}} & \textbf{\begin{tabular}[c]{@{}c@{}}MWU\\ (\name{} vs. Baseline)\end{tabular}} \\ \midrule
\name{} & 55.533 (9.456) & 48.400 (8.650) & $W=9.0, p=0.004^{**}$ & \multirow{2}{*}{$U=95.00, p=0.479$} \\ \addlinespace
Baseline  & 50.733 (10.840) & 46.133 (12.035) & $W=6.5, p=0.004^{**}$ &  \\ \bottomrule
\end{tabular}
\end{table*}

\textbf{Participants in both groups reported lower PSQ-20 scores after a single session; the change scores did not significantly differ between conditions.}

As shown in Table~\ref{tab:rq1},
participants using either \name{} (PSQ-20: exact Wilcoxon $W = 9.0, p = 0.004$) or the baseline tool ($W = 6.5, p = 0.004$) reported lower PSQ-20 scores after the photo-based recall session. The between-group comparison of change scores was not significant ($U = 95.00$, $p = 0.479$). Given the session-specific adaptation of PSQ-20 and the absence of a significant difference in change scores, these findings do not establish an incremental stress-reduction benefit of \name{} over the baseline. As an illustrative interview account, one \name{} participant said that revisiting earlier happy photos made them feel \textit{``less anxious''} and \textit{``very joyful''} (\textit{PA05}, translated from Chinese). This self-report does not establish a system effect.

\textbf{\name{} was associated with higher reflection depth scores compared to the baseline tool.}

There is a diverse range of reflection topics in users' documents, most frequently centered on interpersonal relationships (23 documents), personal growth (18), and travel experiences (18).
Two authors (ICC = 0.79) rated the photos in the \name{} condition for adherence to recall cues based on video evidence, finding that 46 out of 70 complied.
The complete \name{} system received higher Explanation and Inference scores than the simplified baseline (Table~\ref{tab:results_2}). Because the conditions differed in multiple bundled features, these differences cannot be attributed to strategic guidance, recall cues, inspiration prompts, summaries, or any other single feature. These item-level recall-depth comparisons were not corrected for multiple testing and should be interpreted as exploratory. Participants described varied experiences: \textit{PA15} used scene-enrichment and inspiration prompts while writing about \textit{``long-distance friendships,''} and others said that questions \textit{``sparked deeper thinking''} (\textit{PA07}, M) or \textit{``structured memories''} (\textit{PA05}, F). No significant differences appeared in \textit{Analysis} ($U=128.00, p=0.52$) or \textit{Overall} depth ($U=136.50, p=0.29$). Users in both groups described the whiteboards as helping them \textit{``notice small details''} (\textit{PA01}, F) and \textit{``recall signs''} (\textit{PB04}, F).

\subsection{Engagement and Workload }
\label{sec:result_of_user_study-engagement_and_workload}

\begin{table*}[!htbp]

\caption{Results for recall depth, engagement, workload, and acceptance for MemoryMate and the baseline, analyzed using Mann--Whitney U tests. The unit of analysis was the participant ($n=15$ per group). Recall depth, engagement, and acceptance were rated on a 5-point scale (higher scores indicate better performance, stronger engagement, or acceptance), while workload was rated on a 7-point scale (higher Demand and Frustration scores reflect greater resource needs or difficulty; higher Performance denotes better task execution). Bonferroni correction was applied to the six engagement items only; recall-depth, workload, and acceptance $p$-values are unadjusted exploratory comparisons. **: $p < 0.01$, *: $p < 0.05$, +: $p < 0.1$.}
\label{tab:results_2}
\begin{tabular}{ccccccccc}
\hline
{\color[HTML]{0A0A0A} }                                                                                               & {\color[HTML]{0A0A0A} }                         & \multicolumn{2}{c}{{\color[HTML]{0A0A0A} }}                                                                                 & \multicolumn{2}{c}{{\color[HTML]{0A0A0A} }}                                                                               & \multicolumn{3}{c}{{\color[HTML]{0A0A0A} Statistics}}                \\ \cline{7-9}

\multirow{-2}{*}{{\color[HTML]{0A0A0A} Category}}                                                                     & \multirow{-2}{*}{{\color[HTML]{0A0A0A} Factor}} & \multicolumn{2}{c}{\multirow{-2}{*}{{\color[HTML]{0A0A0A} \begin{tabular}[c]{@{}c@{}}MemoryMate\\ Mean/S.D\end{tabular}}}} & \multicolumn{2}{c}{\multirow{-2}{*}{{\color[HTML]{0A0A0A} \begin{tabular}[c]{@{}c@{}}Baseline\\ Mean/S.D\end{tabular}}}} & {\color[HTML]{0A0A0A} U}     & {\color[HTML]{0A0A0A} p}     & Sig. \\ \hline
{\color[HTML]{0A0A0A} }                                                                                               & {\color[HTML]{0A0A0A} Analysis}                 & {\color[HTML]{0A0A0A} 2.867}                                 & {\color[HTML]{0A0A0A} 1.356}                                 & {\color[HTML]{0A0A0A} 2.533}                                & {\color[HTML]{0A0A0A} 1.060}                                & {\color[HTML]{0A0A0A} 128.000} & {\color[HTML]{0A0A0A} 0.522} & -    \\
{\color[HTML]{0A0A0A} }                                                                                               & {\color[HTML]{0A0A0A} Inference}                & {\color[HTML]{0A0A0A} \textbf{3.667}}                                 & {\color[HTML]{0A0A0A} 0.900}                                 & {\color[HTML]{0A0A0A} 2.867}                                & {\color[HTML]{0A0A0A} 0.834}                                & 164.000 & \textbf{0.027} & \textbf{*}    \\
{\color[HTML]{0A0A0A} }                                                                                               & {\color[HTML]{0A0A0A} Explanation}              & {\color[HTML]{0A0A0A} \textbf{4.733}}                                 & {\color[HTML]{0A0A0A} 0.961}                                 & {\color[HTML]{0A0A0A} 4.000}                                & 0.535                                                       &162.000 & \textbf{0.024} & \textbf{*}    \\
\multirow{-4}{*}{{\color[HTML]{0A0A0A} Recall Depth}} & {\color[HTML]{0A0A0A} Overall}                  & {\color[HTML]{0A0A0A} 4.200}                                 & {\color[HTML]{0A0A0A} 0.775}                                 & {\color[HTML]{0A0A0A} 3.867}                                & {\color[HTML]{0A0A0A} 0.834}                                & {\color[HTML]{0A0A0A} 136.500} & {\color[HTML]{0A0A0A} 0.294} & -    \\ \hline
{\color[HTML]{0A0A0A} }                                                                                               & {\color[HTML]{0A0A0A} Concentration}            & {\color[HTML]{0A0A0A} 4.267}                                 & {\color[HTML]{0A0A0A} 0.884}                                 & {\color[HTML]{0A0A0A} 4.067}                                & {\color[HTML]{0A0A0A} 0.884}                                & {\color[HTML]{0A0A0A} 127.000} & {\color[HTML]{0A0A0A} 0.531} & -    \\
{\color[HTML]{0A0A0A} }                                                                                               & {\color[HTML]{0A0A0A} Sense of Ecstasy}         & {\color[HTML]{0A0A0A} 4.267}                                 & {\color[HTML]{0A0A0A} 0.884}                                 & {\color[HTML]{0A0A0A} 3.933}                                & {\color[HTML]{0A0A0A} 0.998}                                & {\color[HTML]{0A0A0A} 131.000} & {\color[HTML]{0A0A0A} 0.424} & -    \\
{\color[HTML]{0A0A0A} }                                                                                               & {\color[HTML]{0A0A0A} Doability}                & {\color[HTML]{0A0A0A} 4.267}                                 & {\color[HTML]{0A0A0A} 0.704}                                 & {\color[HTML]{0A0A0A} 3.933}                                & {\color[HTML]{0A0A0A} 0.884}                                & {\color[HTML]{0A0A0A} 137.000} & {\color[HTML]{0A0A0A} 0.289} & -    \\
{\color[HTML]{0A0A0A} }                                                                                               & {\color[HTML]{0A0A0A} Sense of Serenity}        & {\color[HTML]{0A0A0A} 4.333}                                 & {\color[HTML]{0A0A0A} 0.816}                                 & {\color[HTML]{0A0A0A} 4.067}                                & {\color[HTML]{0A0A0A} 0.799}                                & {\color[HTML]{0A0A0A} 134.500} & {\color[HTML]{0A0A0A} 0.334} & -    \\
{\color[HTML]{0A0A0A} }                                                                                               & {\color[HTML]{0A0A0A} Timelessness Feeling}    & {\color[HTML]{0A0A0A} 4.267}                                 & {\color[HTML]{0A0A0A} 0.704}                                 & {\color[HTML]{0A0A0A} 3.933}                                & {\color[HTML]{0A0A0A} 0.961}                                & {\color[HTML]{0A0A0A} 131.500} & {\color[HTML]{0A0A0A} 0.416} & -    \\
\multirow{-6}{*}{{\color[HTML]{0A0A0A} Engagement}}                  & {\color[HTML]{0A0A0A} Intrinsic Motivation}     & {\color[HTML]{0A0A0A} 4.000}                                 & {\color[HTML]{0A0A0A} 0.756}                                 & {\color[HTML]{0A0A0A} 3.733}                                & 0.799                                                       & 131.000                        & {\color[HTML]{0A0A0A} 0.431} & -    \\ \hline
{\color[HTML]{0A0A0A} }                                                                                               & {\color[HTML]{0A0A0A} Mental Demand}            & {\color[HTML]{0A0A0A} \textbf{2.333}}                                 & {\color[HTML]{0A0A0A} 0.723}                                 & {\color[HTML]{0A0A0A} 3.000}                                & {\color[HTML]{0A0A0A} 1.000}                                & 62.500  & \textbf{0.029} & \textbf{*}    \\
{\color[HTML]{0A0A0A} }                                                                                               & {\color[HTML]{0A0A0A} Physical Demand}          & {\color[HTML]{0A0A0A} 1.467}                                 & {\color[HTML]{0A0A0A} 1.685}                                 & {\color[HTML]{0A0A0A} 1.533}                                & {\color[HTML]{0A0A0A} 0.834}                                & {\color[HTML]{0A0A0A} 92.500}  & {\color[HTML]{0A0A0A} 0.398} & -    \\
{\color[HTML]{0A0A0A} }                                                                                               & {\color[HTML]{0A0A0A} Temporal Demand}          & {\color[HTML]{0A0A0A} 1.333}                                 & {\color[HTML]{0A0A0A} 0.990}                                 & {\color[HTML]{0A0A0A} 1.800}                                & {\color[HTML]{0A0A0A} 0.823}                                & {\color[HTML]{0A0A0A} 95.500}  & {\color[HTML]{0A0A0A} 0.450} & -    \\
{\color[HTML]{0A0A0A} }                                                                                               & {\color[HTML]{0A0A0A} Performance}              & {\color[HTML]{0A0A0A} 4.267}                                 & {\color[HTML]{0A0A0A} 1.033}                                 & {\color[HTML]{0A0A0A} 3.933}                                & {\color[HTML]{0A0A0A} 0.799}                                & {\color[HTML]{0A0A0A} 132.000} & {\color[HTML]{0A0A0A} 0.408} & -    \\
{\color[HTML]{0A0A0A} }                                                                                               & {\color[HTML]{0A0A0A} Effort}                   & {\color[HTML]{0A0A0A} \textbf{2.267}  }                               & {\color[HTML]{0A0A0A} 0.704}                                 & {\color[HTML]{0A0A0A} 2.867}                                & {\color[HTML]{0A0A0A} 0.743}                                & 66.500 & \textbf{0.032} & \textbf{*}    \\
\multirow{-6}{*}{{\color[HTML]{0A0A0A} \begin{tabular}[c]{@{}c@{}}Workload\\ (rated 1--7) \end{tabular}}}                    & {\color[HTML]{0A0A0A} Frustration}              & {\color[HTML]{0A0A0A} 1.333}                                 & {\color[HTML]{0A0A0A} 1.234}                                 & {\color[HTML]{0A0A0A} 1.467}                                & 0.743                                                       & 99.500                         & {\color[HTML]{0A0A0A} 0.579} & -    \\ \hline
{\color[HTML]{0A0A0A} }                                                                                               & {\color[HTML]{0A0A0A} Usefulness}               & {\color[HTML]{0A0A0A} \textbf{4.000} }                                & {\color[HTML]{0A0A0A} 0.707}                                 & {\color[HTML]{0A0A0A} 3.467}                                & {\color[HTML]{0A0A0A} 0.738}                                & 155.500 & \textbf{0.058} & \textbf{+}    \\
{\color[HTML]{0A0A0A} }                                                                                               & {\color[HTML]{0A0A0A} Easy to Use}              & {\color[HTML]{0A0A0A} 3.800}                                 & {\color[HTML]{0A0A0A} 0.775}                                 & {\color[HTML]{0A0A0A} 3.867}                                & {\color[HTML]{0A0A0A} 0.743}                                & {\color[HTML]{0A0A0A} 106.500} & {\color[HTML]{0A0A0A} 0.791} & -    \\
\multirow{-3}{*}{{\color[HTML]{0A0A0A} \begin{tabular}[c]{@{}c@{}}Acceptance\end{tabular}}}                  & {\color[HTML]{0A0A0A} Intention to Use}         & {\color[HTML]{0A0A0A} 3.600}                                 & {\color[HTML]{0A0A0A} 0.737}                                 & {\color[HTML]{0A0A0A} 3.333}                                & {\color[HTML]{0A0A0A} 0.976}                                & {\color[HTML]{0A0A0A} 124.000} & {\color[HTML]{0A0A0A} 0.620} & -    \\ \hline
\end{tabular}
\end{table*}

\textbf{\name{} and the baseline tool showed similar engagement and workload levels.}
No significant differences were observed in perceived engagement between \name{} and the baseline tool across all six measured items after applying Bonferroni correction to account for multiple comparisons, as shown in Table~\ref{tab:results_2}.
Task workload was similar across most dimensions. \name{} users reported lower Mental Demand ($p=0.029$) and Effort ($p=0.032$) than the baseline group, but these item-level differences do not establish an overall workload effect or identify the responsible system feature.
Six \name{} users found the task manageable, citing \textit{``intuitive guidance''} that was \textit{``easy to follow without much strain''} (\textit{PA05}, F). Meanwhile, five baseline users noted ease of use but occasional frustration, describing the task as \textit{``not hard''} yet \textit{``a bit tedious at times''} (\textit{PB11}, M). These comments provide contextual accounts of participants' experiences but do not establish a workload effect.

\subsection{Perception and Interaction}
\label{sec:result_of_user_study-perception_and_interaction}

Both tools received comparable ratings in terms of perceived usefulness, ease of use, and intention to use ($p > 0.05$), although \name{} showed a slight trend toward higher perceived usefulness ($p = 0.06$), as shown in Table~\ref{tab:results_2}.
However, around four participants in each group mentioned limitations, citing \textit{``slow and sometimes inaccurate''} replies (\textit{PA09}, F) or \textit{``questions felt robotic''} (\textit{PB10}, M).
These comments highlight the need for faster, more natural interactions to enhance adoption, motivating our subsequent analysis of interaction patterns.

\begin{table*}[!htbp]
\centering
\caption{Categories and average counts of user messages per participant, reporting means (M) and standard deviations (SD) for the \name{} group and the baseline group. The unit of analysis was the participant ($n=15$ per group). These are descriptive summaries; the study was not designed to compare individual categories inferentially.}
\label{tab:user_message_dimensions}
\begin{tabular}{p{2.5cm} | p{4cm} | p{4cm} | p{0.6cm} | p{0.6cm}}
\hline
\multicolumn{1}{c|}{\multirow{2}[4]{*}{\textbf{Category}}} & \multicolumn{1}{c|}{\multirow{2}[4]{*}{\textbf{Definition }}} & \multicolumn{1}{c|}{\multirow{2}[4]{*}{\textbf{Examples }}} & \multicolumn{2}{c}{\textbf{Count M(SD)}} \bigstrut\\
\cline{4-5}          &       &       & \multicolumn{1}{c|}{\textbf{A}} & \multicolumn{1}{c|}{\textbf{B}} \\
\hline
\multicolumn{5}{c}{\textbf{Content \& Intent Dimension}} \bigstrut\\
\hline
Memory \newline Content \& \newline Sharing  \cite{Recall_by_photo_Picture-Prompted_Reminiscence} & Describes specific past events or scenes from photos, aiming to share experiences. & "Two summers ago, I climbed a mountain with a close high school friend." & 12.36 (4.85) & 8.50 (3.76) \\\\ \hline
Emotional \newline Expression   \cite{Fitzpatrick2017,Recall_by_photo_Picture-Prompted_Reminiscence} & Expresses immediate or recalled emotional states tied to events or current life. & "This trip added extraordinary happy memories and sustained our friendship; I was so happy." & 16.21 (6.88) & 11.50 (5.05) \\\\ \hline
Reflection  \cite{Recall_by_photo_Picture-Prompted_Reminiscence} & Examines past events or current states for meaningful insights. & "This made me understand the value and strength of teamwork." & 4.14 (2.81) & 2.71 (1.86) \\\\ \hline
Seeking \newline Support \& \newline Guidance \cite{ComPeer} & Raises needs or requests assistance related to recall or current challenges. & "Yes, but I haven't found a way; do you have any suggestions?" & \textbf{5.64 (4.09)} & 2.50 (2.18) \\ \hline
\multicolumn{5}{c}{\textbf{Emotional Tone Dimension}} \\ \hline
Positive  \cite{Recall_by_photo_Picture-Prompted_Reminiscence} & Conveys solely positive emotions (\eg joy, nostalgia). & "Celebrating a birthday with friends was so happy." & 9.93 (4.52) & 7.57 (4.13) \\\\ \hline
Negative  \cite{Pascoe31122020,Recall_by_photo_Picture-Prompted_Reminiscence} & Conveys solely negative emotions (\eg stress, sadness). & "Returning to work life felt even more detached." & 3.64 (3.20) & 3.07 (1.54) \\\\ \hline
Neutral  \cite{Recall_by_photo_Picture-Prompted_Reminiscence} & Describes events or states without clear emotional valence. & "That morning, many watched the sunrise; some laid sleeping bags on grass." & 21.43 (7.59) & 16.43 (6.88) \\\\ \hline
Mixed  \cite{Fitzpatrick2017} & Combines positive and negative emotions (\eg happy yet shy). & "The diploma felt real, but doing my master's in the same place lessened the joy." & 3.79 (3.89) & 2.36 (1.50) \\\\ \hline
\multicolumn{5}{c}{\textbf{Interaction Behavior Dimension}} \\ \hline
Narration  \cite{Recall_by_photo_Picture-Prompted_Reminiscence} & Spontaneously describes events, emotions, or states without prompting. & "This photo was taken at a music festival with a singer." & 2.64 (2.01) & 1.29 (0.99) \\\\ \hline
Questioning  \cite{ComPeer} & Poses questions or seeks responses from the CA. & "Where do people in this city go at night?" & \textbf{1.29 (1.58)} & 0.43 (0.51) \\ \hline
Direct Response to CA \cite{ComPeer} & Directly addresses or reacts to CA-initiated messages or prompts. & "Yes, I tried to change my walking environment as much as possible." & 14.00 (4.35) & 11.07 (5.98) \\ \hline
Divergence  \cite{Recall_by_photo_Picture-Prompted_Reminiscence} & Links to unrelated content, shifting focus from the current topic. & "My sister has a cat named Cha Cha at home." & 1.00 (1.37) & 0.36 (0.63) \\ \hline
\end{tabular}
\end{table*}

\textbf{The complete \name{} system had more dialogue turns than the simplified baseline.} \name{} users produced significantly more dialogue turns ($769$ turns across $15$ participants, $M=51.27, SD=15.62$) than the baseline users ($538$ turns across $15$ participants, $M=35.87, SD=13.45; p=0.03$), despite the baseline group uploading more photos
($6.4$ vs. $4.7$ on average).
This group-level difference cannot identify which bundled feature shaped interaction. One \name{} participant said, \textit{``It kept asking questions, so I kept responding''} (\textit{PA07}, M); a baseline participant described uncertainty about \textit{``what to say next''} (\textit{PB10}, M). Some \name{} users also called for greater diversity, noting that questions occasionally \textit{``felt similar''} (\textit{PA09}, F).

Message-level response lengths and categories differed across \name{}'s strategy labels. \name{} predominantly used visual guidance ($69.01\%$), scene enrichment ($23.59\%$), emotional support ($4.58\%$), and cognitive reframing ($2.82\%$) during interactions. Response lengths varied across strategy labels ($p=0.001$); visual-guidance and scene-enrichment messages had longer subsequent responses than emotional-support messages in the reported pairwise comparisons ($p=0.03$ and $p=0.05$, respectively). These descriptive message-level patterns do not identify causal strategy effects. Because messages from the same participant may be correlated, the reported comparisons treat messages as observations and should be treated as exploratory. Participants also described varied experiences: \textit{PA03} said, \textit{``It helped me recall more details,''} whereas \textit{PA06} described emotional-support messages as repetitive.

\textbf{\name{} users sent more support-seeking messages.} As shown in Table~\ref{tab:user_message_dimensions}, the \name{} group had a higher mean count of Seeking Support \& Guidance messages ($M=5.64, SD=4.09$) than the baseline group ($M=2.50, SD=2.18$).
Within-group analysis showed that Emotional Expression occurred most frequently in the \name{} group ($42.27\%$), exceeding Memory Sharing, Reflection, and Seeking Support and Guidance ($p<0.001$); the baseline group showed the same distributional pattern. These category tests treat messages as observations, so they should be read as descriptive patterns rather than inferential effects. The between-group difference in Seeking Support \& Guidance is an observed difference in participant-level message counts and cannot identify the responsible system feature.

\textbf{\name{} users sent more questioning messages, while direct responses dominated interactions in both groups.} The \name{} group had a higher mean count of Questioning messages ($M=1.29, SD=1.58$) than the baseline group ($M=0.43, SD=0.51$). No notable differences emerged in Narration, Direct Response to CA, or Divergence.
However, within-group analyses show that Direct Response to CA remained the predominant behavior for both groups, significantly exceeding all other interaction types ($p < 0.001$).
These observed message-category patterns show more questioning in the complete-system condition, while direct responses predominated in both conditions; the bundled comparison does not identify a causal mechanism.

\textbf{Emotional tendencies were similar across both groups, with neutral emotions prevailing.} No differences emerged in emotional categories (Positive, Negative, Neutral, Mixed). Within both groups, Neutral emotions were the most frequently coded category, outpacing Positive, Negative, and Mixed (all $p<0.001$), with Positive exceeding Negative and Mixed ($p<0.001$).

\section{Field Study}
\label{sec:field_study}
To investigate how participants interacted with and perceived a non-clinical conversational tool for photo-based memory recall and self-reflection during daily usage (RQ3), we conducted a seven-day field study with 12 participants.

This study attempts to qualitatively assess \name{}'s usage in daily practices, so we did not apply power analysis to determining the sample size. Instead, we refer to a sample size of 12 used in previous HCI qualitative studies (\eg \cite{Qualitative_Investigation,Watercooler_chi25}).

\subsection{Field Study Design}
\label{sec:field_study-experimental_design}

\subsubsection{System.}
\label{sec:field_study-exper-system}

\begin{figure}[hbtp]
    \centering
    \includegraphics[width=0.9\textwidth]{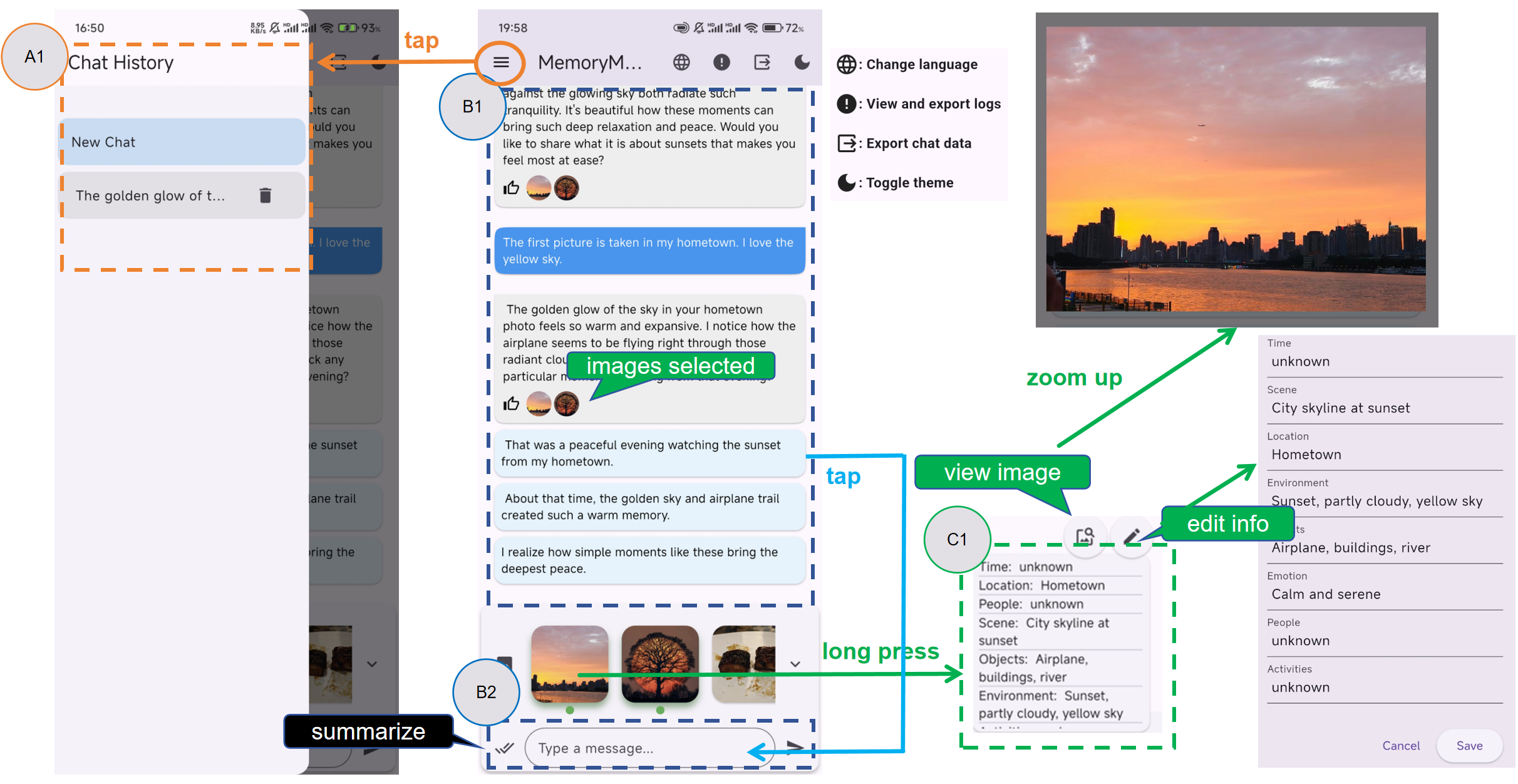}
    \caption{\name{}'s mobile interface comprises three functional components:
    a chat session selector (A1),
    an image analysis panel (C1),
    and a dialogue area (B1) with a control panel containing a Summarize button,
    text input field, and Send Message button (B2). }
    \label{fig:mobile_MemoryMate}
\end{figure}

To support convenient daily usage, we developed an Android mobile app of \name{} (Figure~\ref{fig:mobile_MemoryMate}) with similar features to its web app version except the whiteboard.

\subsubsection{Participants.}
\label{sec:field_study-exper-participants}

We recruited 12 participants (4 female, 8 male; 6 via recruitment posts and 6 through word of mouth, marked from \textit{U01} - \textit{U12}), who expressed interest in our photo-based conversational memory recall and reflection.
Across all 12 participants, ages were 55, 21, 26, 21, 20, 21, 23, 19, 21, 19, 19, and 22 ($M=23.92$, $SD=9.99$, range 19--55). One 55-year-old female participant was included to explore use beyond the primary student sample; the remaining 11 participants were aged 19--26 ($M=21.10$, $SD=2.07$).
Four participants (\textit{U02}, \textit{U06}, \textit{U07}, and \textit{U09}) had participated in our prior between-subjects user study and were included to observe experiences across a longer period of use.

\subsubsection{Procedure.}
\label{sec:field_study-exper-procedure}

After giving their consent, participants installed \name{} on their personal Android devices and received a comprehensive usage tutorial.
Participants were required to conduct at least three photo-based conversational recall sessions within seven days, and there were no restrictions on recall timing or themes.
We encouraged users to use the voice-to-text function of the input method to minimize physical interaction demands.
Following each session, participants completed a structured questionnaire.
After seven days, they attended a semi-structured interview to review past conversations, reflect on deeper insights gained through system usage, and share their subjective experiences.
They received 100 CNY compensation after completing the study.

The consent and data-handling procedures described in \autoref{sec:user_study-procedure} also applied to this deployment, including the three-month follow-up. The additional week of access was arranged before the study. After the seven-day study, we informed participants that \name{} would remain available for one more week, and we did not instruct them to continue or stop using it. The initial informed consent covered the recording and research use of dialogue logs during this additional week.

\subsubsection{Measurements.}
\label{sec:field_study-exper-measurements}

We collected post-session questionnaires from 64 system usages, capturing emotional states (1-5 from Very Negative to Very Positive) before and after the session, interaction types (Correcting Information, Describing Memories, Reflecting on Memories), content themes (Interpersonal Relationships, Personal Growth, Travel, Daily Activities, Others), reflection effectiveness scores (1--5 scale from poorest to best), and open-ended feedback on user experiences and system issues.

We also gathered chat logs and images, calculating usage duration, user message count, and the frequency of the four strategies employed by the system.

Two authors coded all user messages deductively using the same three-dimensional codebook that was applied in the user study (\autoref{tab:user_message_dimensions}): Content \& Intent, Emotional Tone, and Interaction Behavior, with the categories adopted from prior work~\cite{Recall_by_photo_Picture-Prompted_Reminiscence, ComPeer, Fitzpatrick2017, CReBot, ServiceRobot}. Because the codebook and its category definitions were unchanged, we did not compute a separate intercoder reliability statistic for the field-study messages; we report these category counts descriptively to examine how users responded to the system's different strategies.

\subsection{Field Study Results}
\label{sec:field_study-results}

\subsubsection{Temporal Usage Patterns.}
\label{sec:field_study-results-temporal_patterns}

\begin{figure}[htbp]
    \centering
    \includegraphics[width=1.0\textwidth]{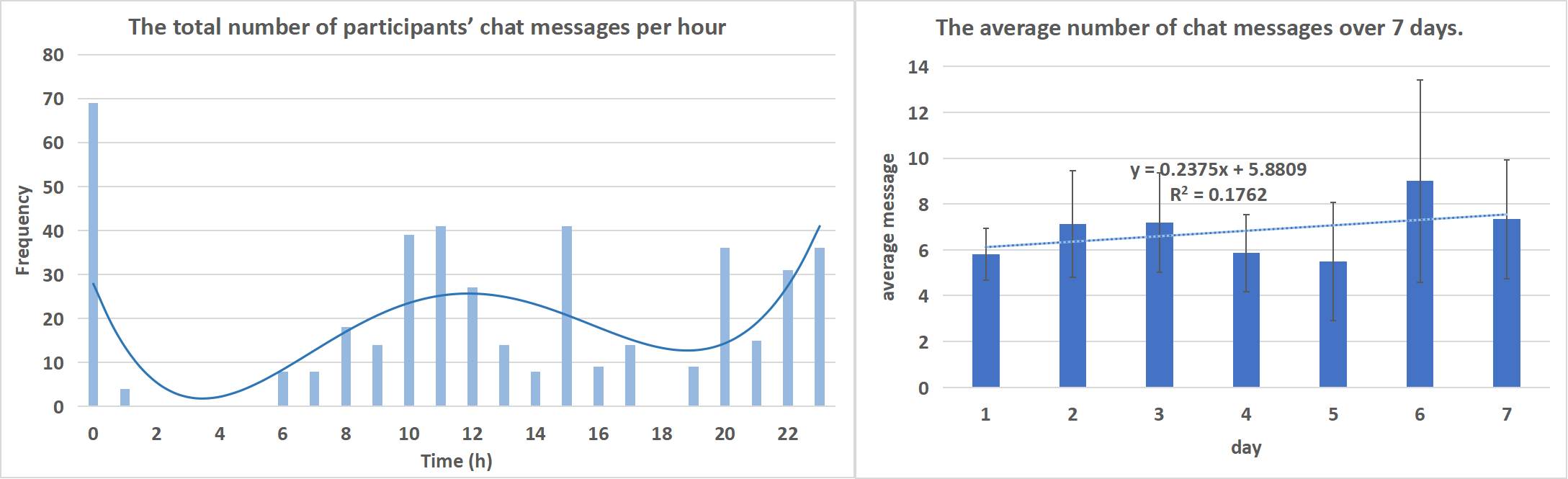}
    \caption{Chat message quantities of participants over hourly (left, daily) and daily (right, weekly) timeframes.}
    \label{fig:fieldstudy_time}
\end{figure}

In total, 12 participants sent 441 messages (mean message length: 18.9 Chinese characters, SD = 14.00) across 64 conversation sessions using \name{}.
As shown in Figure \ref{fig:fieldstudy_time},
users demonstrated flexible engagement, with 9 participants active during at least three of the four time intervals (0--6, 6--12, 12--18, and 18--24). However, 3 users maintained fixed routines, exemplified by \textit{U02}'s statement: \textit{"I usually have such conversations at day's end."}
A linear regression of daily message volume on study day, pooling day-level observations across participants, revealed a positive association between the study day and daily message volume ($\beta$ = 0.24, $R^2$ = 0.18). Because day-level observations are nested within participants, this pooled regression is descriptive and does not account for individual-level clustering.
Participants reported increasing familiarity through prolonged use (\textit{U07}, \textit{"My understanding deepened as the system covered diverse scenarios"}), with some requiring adaptation periods (\textit{U09}, \textit{"Only on Day 3 did I realize how to incorporate personal photos effectively"}).

The main analyses of the field deployment are based on the seven-day study period and exclude conversations from the additional week described in \autoref{sec:field_study-exper-procedure}. During that week, the system's access record showed that five participants used \name{} between one and three times. Dialogue logs from this week were saved, but their content was not included in the analyses; no additional questionnaires or interviews were administered. We present this continuation as an exploratory observation of voluntary use; it does not establish that novelty effects were mitigated.

\subsubsection{Conversation Topics and behaviors.}
\label{sec:field_study-results-topic_and_behavior}

\begin{table}[htbp]
   \centering
   \caption{Distribution (\%) of the strategies that \name{} uses in conversation sessions of different topics.}
   \label{tab:photos_distribution}
   \begin{tabular}{lcccc}
     \toprule
     \textbf{Topic of Conversations} & \textbf{Visual} & \textbf{Scene} & \textbf{Emotional} & \textbf{Cognitive} \\
     & \textbf{Guidance} & \textbf{Enrichment} & \textbf{Support} & \textbf{Reframing} \\
     \midrule
     Personal Growth & 7.48 & 10.28 & 47.66 & 34.58 \\
     Daily Routines & 28.10 & 17.35 & 33.06 & 21.49 \\
     Travel & 35.59 & 22.03 & 28.82 & 13.56 \\
     Social Interactions & 16.24 & 17.95 & 46.15 & 19.66 \\
     \bottomrule
   \end{tabular}
 \end{table}

Across 64 conversation sessions, the most frequent topics included daily routines (36\%, 23/64), travel and social interactions (28\% each, 18/64), and personal growth (22\%, 14/64). Less frequent topics (<5\%) included food, festivals, games, and competitions.

\autoref{tab:photos_distribution} shows the distribution of \name{}'s adopted strategies in different conversations. We found that \name{} mostly adopted the emotional support strategy when the photo-based recalled memory is about personal growth (47.66\%) or social interactions (46.15\%).
The visual guidance strategy was adopted the most when the conversations are about travel (35.59\%) and the second when they are about daily routines (28.10\%).

Participants engaged in descriptive memory recall in nearly all conversations (97\%, 62/64), with only two exceptions where users fixated on correcting image analysis or CA inaccuracies. For example, U09 stalled recollection by debating forest biome classifications (\eg temperate vs. subtropical).

Only 17\% (11/64) of user feedback involved correcting image or CA responses, indicating that participants prioritized the memory recall experience over photo interpretation accuracy.

\subsubsection{Reflection Patterns Observed with \name{}.}
\label{sec:field_study-results-how_MM_supports_reflection}

Participants reported reflection in 42\% (27/64) of conversation sessions.

These 27 sessions are those in which participants selected ``reflecting on memories'' as one of the main types of the conversation in the post-session questionnaire (this item allowed multiple selections). To characterize how reflection arose in them, two authors independently read the corresponding open-ended questionnaire descriptions and conversation records and assigned each session to a single primary trigger; the two authors agreed on all 27 sessions, so no disagreement resolution was needed. The assigned categories were (1) the system's photo analysis and contextual information (14 sessions), (2) the agent's dialogue acts, such as questioning and divergent reasoning (9 sessions), and (3) the user's correction of an inaccurate photo description (4 sessions). The categories are mutually exclusive and cover all 27 sessions (14 + 9 + 4 = 27). This categorization is an inductive, post hoc description of the sessions in which participants reported reflection, and it is independent of the three-dimensional message codebook used in \autoref{sec:field_study-exper-measurements}; it should not be read as a validated framework, as mutually exclusive psychological mechanisms, or as evidence that a particular strategy caused reflection.

In 14 cases coded as involving reflection, the analysis panel's metadata and contextual information were part of the interaction sequence; for example, \textit{U08} remarked, \textit{``The information it provided made me notice small details like the number of candles I had missed.''}

Participants were often impressed by the system's ability to infer rich context from minimal visual cues. \textit{U09} praised how it avoided shallow guesses (\eg not mistaking volunteering for trash disposal).

In 9 cases, the coded primary trigger was the agent's dialogue acts, such as questioning and divergent reasoning. \textit{U06} remarked, \textit{``It uses rhetorical questions to push proactive thinking.''} \textit{U04} added, \textit{``It guides you to explore different perspectives through divergent reasoning.''}

The other 4 cases revealed a distinct reflective pattern: users deepened their thinking by correcting the system's inaccuracies in photo descriptions. \textit{U04} remarked, \textit{``Refining details it misidentified pushed me to reflect more critically.''}

\subsubsection{Impact on User's Emotion States.}
\label{sec:field_study-results-impact_on_users_emotion_states}

Neutral emotions predominated in pre-session self-reports (41/64), whereas slightly positive was the most frequent post-session rating (32/64). Emotional-state ratings were unchanged in 29/64 sessions and higher after the conversation in 34/64 sessions. These session-level self-reports do not establish that the system caused the changes. Experiences also varied within participants: in one session, \textit{U01} reported recalling previously unnoticed details after prompts but rated their mood lower after the session and noted repeated messages; in another session, \textit{U01} reflected that ``life has its own rhythms'' while recalling the growth of a succulent and reported a very positive post-session rating.
\textit{U03}, \textit{U05}, and \textit{U10} showed minimal emotional fluctuation (change frequency $\leq$1). \textit{U03} remarked, \textit{``I felt calm throughout---the system barely affected my mood.''} Other participants exhibited changes in at least 2 conversations.

The only emotional decline involved a birthday party memory. \textit{U08} initially described it as a joyful celebration but later expressed regret over lost connections, missing that time.

\begin{table}[htbp]
\centering
\caption{Distribution of user response categories across strategies. All values are percentages (\%).}
\label{tab:strategy_analysis_final}
\footnotesize
\sisetup{table-format=2.2}
\begin{tabular}{l S S S S}
\toprule
\textbf{Category} & {\textbf{Visual Guidance}} & {\textbf{Scene Enrichment}} & {\textbf{Emotional Support}} & {\textbf{Cognitive Reframing}} \\
\midrule
\multicolumn{5}{c}{\textbf{Content \& Intent Dimension}} \\
\cmidrule(lr){1-5}
Memory Content \& Sharing & 50.00 & 53.42 & 48.30 & 34.29 \\
Emotional Expression & 60.47 & 93.15 & 78.41 & 78.10 \\
Reflection & 12.79 & 26.03 & 22.73 & 34.29 \\
Seeking Support \& Guidance & 1.16 & 5.48 & 10.23 & 11.43 \\
\cmidrule(lr){1-5}
\multicolumn{5}{c}{\textbf{Emotional Tone Dimension}} \\
\cmidrule(lr){1-5}
Positive & 43.02 & 46.58 & 50.00 & 59.05 \\
Negative & 13.95 & 17.81 & 15.91 & 14.29 \\
Neutral & 34.88 & 21.92 & 28.41 & 21.90 \\
Mixed & 8.14 & 13.70 & 5.68 & 4.76 \\
\cmidrule(lr){1-5}
\multicolumn{5}{c}{\textbf{Interaction Behavior Dimension}} \\
\cmidrule(lr){1-5}
Narration & 93.02 & 90.41 & 71.02 & 85.71 \\
Questioning & 0.00 & 4.11 & 7.39 & 8.57 \\
Direct Response to CA & 44.19 & 49.32 & 40.91 & 31.43 \\
Divergence & 2.33 & 4.11 & 8.52 & 3.81 \\
\bottomrule
\end{tabular}
\end{table}

\subsubsection{Differential Effects of Strategies.}
\label{sec:field_study-results-differential_effects_of_strategies}

Over the study period, the four strategies were used a total of 441 times, with frequencies from high to low: emotional support (176, 39.91\%), cognitive reframing (105, 23.81\%), visual guidance (86, 19.50\%), and scene enrichment (74, 16.78\%).

\autoref{tab:strategy_analysis_final} categorizes user responses to \name{}'s messages employing these strategies.

In the content and intent dimension, scene-enrichment messages were followed by the highest observed rates of shared memory (53.42\%) and emotional expression (93.15\%).

In comparison, visual-guidance messages were followed by emotional expression in 60.47\% of coded responses.
Cognitive reframing messages were followed by coded reflection in 34.29\% of responses. In one session about tending succulents, \textit{U01} wrote that the recall prompted reflection that ``life has its own rhythms'' and that following those rhythms could help one face challenges. This is a participant account of that session, not evidence that the strategy produced a clinical or causal cognitive change.
Responses following emotional-support and cognitive-reframing messages were coded as seeking support and guidance in 10.23\% and 11.43\% of cases, respectively.

Regarding emotional tone, responses to cognitive reframing messages were most positive (59.05\%), followed by emotional support messages (50.00\%).

These response distributions do not show that a strategy transformed participants' interpretations. Scene-enrichment messages were followed by emotional expression that was sometimes coded as negative (17.81\%) or mixed (13.70\%).
For instance, in responses to bittersweet memories (\eg joyful celebrations followed by faded relationships), the strategy's poetic metaphors (\eg framing mementos as "time's amber", \textit{U08}) preserved emotional complexity without resolution.

For interaction behaviors, responses following cognitive-reframing messages had the highest observed questioning rate (8.57\%) and lowest direct-response rate (31.43\%) among the strategy categories.

This descriptive pattern may be useful for future investigation, but it does not establish that the strategy caused curiosity or reduced reply compliance.

In contrast, responses following emotional-support messages were coded as divergent thinking in 8.52\% of cases.

\subsubsection{Effects of \name{}'s responses to users' negative messages.}
\label{sec:negative_messages}

\begin{table}[htbp]
\centering
\caption{Distributions of \name{}'s strategies in response to user's negative messages (N=33) and user's follow-up sentiments.}
\label{tab:user_response_distribution}
\renewcommand{\arraystretch}{1.0}
\setlength{\tabcolsep}{4pt}

\begin{tabular}{llccccc}
\toprule
\multirow{2}{*}{\textbf{Initial State}} & \multirow{2}{*}{\textbf{System Strategy}} & \multicolumn{5}{c}{\textbf{User's Follow-up Response}} \\
\cmidrule(lr){3-7}
 & & \textbf{Positive} & \textbf{Neutral} & \textbf{Negative} & \textbf{Mixed} & \textbf{No Response} \\
\midrule

\multirow{9}{*}{\makecell[l]{\textbf{User Negative} \\ \textbf{Messages} \\ (N=33)}}

& \textbf{Emotional Support} & 5 & 1 & 3 & 0 & 2 \\
& \textit{(N=11, 33.33\%)} & (45.45\%) & (9.09\%) & (27.27\%) & (0.00\%) & (18.18\%) \\
\addlinespace[3pt]

& \textbf{Scene Enrichment} & 1 & 3 & 0 & 0 & 1 \\
& \textit{(N=5, 15.15\%)} & (20.00\%) & (60.00\%) & (0.00\%) & (0.00\%) & (20.00\%) \\
\addlinespace[3pt]

& \textbf{Cognitive Reframing} & 6 & 1 & 4 & 0 & 3 \\
& \textit{(N=14, 42.42\%)} & (42.86\%) & (7.14\%) & (28.57\%) & (0.00\%) & (21.43\%) \\
\addlinespace[3pt]

& \textbf{Visual Guidance} & 1 & 0 & 1 & 0 & 1 \\
& \textit{(N=3, 9.09\%)} & (33.33\%) & (0.00\%) & (33.33\%) & (0.00\%) & (33.33\%) \\

\bottomrule
\end{tabular}
\end{table}

\autoref{tab:user_response_distribution} shows the distributions of \name{}'s strategies when responding to users' negative messages ($N=33$). \name{} most often used cognitive reframing ($N=14$) and emotional-support strategies ($N=11$). In 6 and 5 respective instances, users' subsequent messages were coded as positive; these counts describe conversational sequences and do not demonstrate psychological improvement. For example, while recalling a painful experience, \textit{U10} wrote that the agent kept seeking points that could comfort them and that they noticed ``bright points'' in their sadness; their post-session mood rating nevertheless remained slightly negative.

\subsubsection{Three-Month Follow-up.}
\label{sec:long-term_impact}

Three months after the field study, we contacted all 12 participants by email and WeChat and asked two questions: whether they still remembered the memory they had recalled during the field study, and whether they had noticed any subsequent changes in their practices. Ten participants replied in writing. We treated a reply as remembering the memory when the participant described the event, or their feelings at the time, without needing further details from us. Because these were brief written exchanges rather than recorded interviews, we did not transcribe or qualitatively code them: we tallied whether each participant reported remembering and whether they described a change, and kept the examples recorded at the time; the exchanges were later deleted under the same retention policy described in the Procedure section (six months after collection).
Eight of the ten participants reported remembering the recalled memory, and seven described some change in their practices. The examples recorded at the time illustrate that these accounts mixed changes already adopted with stated intentions: \textit{U10} reported remembering their mental state while preparing a gift and ``re-understanding'' their emotions, whereas \textit{U03} described wanting to record key moments or scenes at the end of a day, which is an intention rather than a change already made. Because the exchanges are no longer available, we cannot report a reliable count of adopted changes versus intentions.
Because these accounts are retrospective, come from ten of the twelve participants, and have no comparison condition, they do not establish that \name{} caused any change or produced long-term benefits.

\section{Discussion}
\label{sec:discussion}

\subsection{Answers to Research Questions}
\label{sec:discussion-efficacy_and_user_interaction}

\subsubsection{RQ1: How can conversational agents be designed to guide university students in photo-based memory recall and reflection?}
\label{sec:discussion-effi-RQ1}

We implemented a set of strategies in \name{}, including recall cues to initiate a conversational session, chat strategies during the conversation, and inspiration prompts next to each agent's message. Our studies describe how participants used and responded to these features during photo-based memory recall and reflection.
For example, 46 of 70 photos in the \name{} condition matched system suggestions (\autoref{sec:result_of_user_study-recall_outcomes}); this describes alignment with the cues rather than demonstrating that the cues triggered reflection.
During dialogues, the complete system yielded significantly more interaction turns than the simplified baseline (\autoref{sec:result_of_user_study-perception_and_interaction}). In the field study, scene-enrichment messages were associated with more emotional expression, and cognitive-reframing messages were more often followed by coded reflection. These descriptive patterns do not identify the independent effects or psychological mechanisms of individual strategies.
The observed patterns should not be read as evidence of cognitive-therapy mechanisms, therapeutic alliance, psychological safety, or lower cognitive load. Participants did describe inspiration prompts as helping them structure memories (\autoref{sec:result_of_user_study-recall_outcomes}), but the bundled baseline comparison cannot identify which feature produced this experience.

\subsubsection{RQ2: How do users' outcomes and experiences in photo-based memory recall and reflection differ between the complete system and a simplified photo-chat baseline?}
\label{sec:discussion-effi-RQ2}

Compared with the simplified baseline, \name{} participants' written recall documents received higher scores on two reflection dimensions, and \name{} users produced more dialogue turns. Users primarily responded directly to system prompts rather than engaging in unguided narratives (\autoref{sec:result_of_user_study-perception_and_interaction}); this is an observed interaction pattern, not evidence that the system eased cognitive burden.

Within this guided interaction, users prioritized expressing immediate feelings over abstract reflection (\autoref{sec:result_of_user_study-perception_and_interaction}). This emotional focus was accompanied by a consistent tilt toward neutral and positive tones, observed alongside the curated nature of personal photo collections \cite{Recall_stress_reduce_PursuingHappy} and the system's empathetic tone \cite{liu-etal-2021-towards}.

Compared to the baseline condition, \name{} users sought more support and asked more questions. 

Because the complete system and simplified baseline differed in multiple bundled features, the study cannot determine why \name{} users sought more support and asked more questions. We do not interpret these patterns as evidence of therapeutic alliance.

The design offers recall cues and inspiration prompts that may have shaped how users continued the conversation, but this study was not designed to isolate their contributions.

The complete system included inspiration prompts that were absent from the simplified baseline, but the present design cannot establish whether they explain the observed difference in support-seeking and questioning behaviors.

\subsubsection{RQ3: How do users interact with and perceive the complete system during daily photo-based memory recall and reflection?}
\label{sec:discussion-effi-RQ3}

In the field study, participants frequently discussed daily routines, travel, social interactions, and personal growth with \name{} using uploaded photos (\autoref{sec:field_study-results-topic_and_behavior}).

\name{} adapted its strategies based on these different topics (\autoref{tab:photos_distribution}).

Specifically, \name{} most frequently used visual guidance for travel photos. For memories about personal growth or social interaction, it more often used emotional-support strategies. These are observed strategy distributions rather than evidence of cognitive-therapy processes.

This content-sensitive adaptability indicates \name{}'s potential to cater to diverse users by responding to the specific life themes in their photos.

Session-level emotional-state ratings were often unchanged or higher after conversations (\autoref{sec:field_study-results-impact_on_users_emotion_states}), and responses following emotional-support and cognitive-reframing messages were often coded as positive (\autoref{sec:field_study-results-differential_effects_of_strategies}). These patterns do not establish psychological improvement or the causal effects of those strategies.

In some conversations about negative emotions (\autoref{sec:negative_messages}), users' subsequent messages were coded as positive. These conversational sequences do not demonstrate psychological improvement or the effectiveness of CBT strategies. Overall, our work explores how a non-clinical photo-recall and self-reflection tool can combine visual analysis with conversational strategies for the local university-student sample studied; its applicability to other groups remains untested.

\subsection{Implications for Reflection Design}

Our field study also revealed three coded patterns associated with reflection (\autoref{sec:field_study-results-how_MM_supports_reflection}), \ie the system's visual analysis, the agent's dialogue acts like questioning and divergent reasoning, and the users' corrections of the system's analytical mistakes.
These findings are in line with previous HCI work in reflection design and shed light on future research topics on AI-guided photo-based reflections.
First, the visual analysis of uploaded photos and \name{}'s questions facilitate users' intentional \textit{inquiry} of their memory, which is an important dimension of fostering reflections~\cite{Baumer2015}.
Correspondingly, a future topic would be \textit{what visual content of a photo is particularly helpful as a starting point of reflection, and how AI can recognize and leverage it to promote reflection?}
\name{} currently extracts the photo's meta-data, detects physical elements, generates a description, and adopts visual guidance and scene enrichment text-based conversation strategies. It would be exciting if future work can comprehensively explore the values of each type of visual content and promotion approaches in other modalities.
For example, generative images have been shown to facilitate disclosure of mentally demanding issues \cite{Zhang2024MentalImagerEG} and may be also helpful for promoting reflection, \eg by generating alternatives \cite{Baumer2015} to an event depicted in the photo.

Second,
during interaction,
users share additional contextual information, \eg identifying people or emotional context in the photos.

This pattern of recalling during interaction aligns with a constructivist view of memory, where each narration is shaped by current goals, available cues, and present affect \cite{Conway2000TheCO}.
\textit{Could the system track the  nuances of users' lived experience to support meaningful reflections in the long-term usage? }
\name{} currently supports memory recall and reflections based on uploaded photos and dialog history within a session. 
However, human memory of past events is fluid and continuously reconstructed.
Users may reinterpret their memories about an event when viewing different photos in different chat sessions or recently experiencing a new situation.
To reflect this evolving nature of memory, the system could cluster the users' shared information across sessions and visualize it in a timeline, so that users can observe how their constructed memory shifts over time.
In short, the system should not hand down a final verdict of users' memory but help users notice their shifts of recalled memory to reflect on their lived experiences.

Third, \name{} sometimes misread photos. Although a small number of participants corrected inaccuracies while elaborating on a memory, such errors can also mislead recall, anchor interpretations, or undermine trust. They should not be designed intentionally as a reflection technique.

Future systems should distinguish observable photo content, user-confirmed memories, and model-generated interpretations; communicate uncertainty; invite users to correct inferences; and avoid adding unverified narrative details.

\subsection{Balancing Emotional Resonance and Positive Reflection}
\label{sec:discussion-balancing_emotional_resonance_and_positive_reflection}

Our field-study coding suggests a design trade-off: scene-enrichment messages were associated with emotional expression (93.15\% of responses), including negative or mixed responses (31.5\%), whereas cognitive-reframing messages were more often followed by coded reflection (34.3\%) and positive responses (59.1\%). These descriptive associations do not establish strategy effects.

Both emotional exploration and positive meaning-making benefit well-being \cite{Recall_by_photo_Picture-Prompted_Reminiscence, Rubin2005, ComPeer, Fitzpatrick2017}, but supporting both simultaneously is challenging.

One approach is to let users choose between immersive emotional exploration and guided positive reflection based on their needs. A key design implication is layered guidance:
start with concrete, less emotional strategies, then introduce abstract or evocative ones like cognitive reframing only when the user is ready.

Furthermore, instead of using one strategy per turn, a more sophisticated approach sequences multiple strategies \cite{cheng2022improving}. For example, use scene enrichment to evoke emotional details, then cognitive reframing to build a constructive perspective.

\subsection{From Recalling the Past to Informing the Future}
\label{sec:discussion-from_recalling_the_past_to_informing_the_future}

A key observation is that the complete-system condition showed different message-category patterns from the simplified baseline.
While both groups engaged in emotional recall, participants in the complete-system condition had higher participant-level counts of support-seeking and exploratory-questioning messages than participants in the simplified-baseline condition (\autoref{sec:result_of_user_study-perception_and_interaction}). The bundled comparison does not establish that strategic guidance caused a behavioral shift.
In the field study, 27 of 64 sessions were coded as involving reflection (\autoref{sec:field_study-results-how_MM_supports_reflection}). These descriptive coding results indicate that some participants used the interaction for sense-making, but do not establish how any system feature, selected photo, or participant circumstance produced that use.
Turning memory into meaning is a design aspiration discussed in prior reflection research~\cite{ComPeer, Fitzpatrick2017}; the present studies do not establish personal-growth or well-being benefits.

Accordingly,
future research could explore mining actionable insights from the user photos and dialogue history with the system.
While users in our study demonstrated a tendency to seek guidance for current challenges based on past photos, future systems could further extract ``life lessons'' or ``coping strategies'' from memory recall sessions.
For instance, the system could identify specific resilience
strategies a user employed during a past difficulty recalled via a photo and attach such strategies to photos with similar persons and scenes, turning the photo collection into a dynamic repository of personal growth.
\textbf{Risks and Ethical Considerations.}
However, the shift from passive recall to active guidance-seeking poses several challenges.
Because memories are reconstructed in dialogue, system misreadings or leading prompts can also distort or anchor the recalled event, and participants may come to treat generated details as their own recollections. As discussed in \autoref{sec:discussion-balancing_emotional_resonance_and_positive_reflection}, generated details that are neither visible in the photo nor confirmed by the user should be flagged as inferences and kept out of persistent memory unless confirmed.

Our study observed repetitive, mechanistic interaction patterns that can undermine user trust (\autoref{sec:result_of_user_study-perception_and_interaction}) \cite{Chaves2021, Silvervarg2013}. Trust is essential for vulnerable self-reflection \cite{Beatty2022EvaluatingTT}.

Furthermore, increased user-system dialogue for guidance heightens ethical responsibilities regarding sensitive data.
There is also a risk of inaccurate or potentially harmful guidance \cite{EMemoryMindBrain}.

To address these concerns, future systems could refrain from giving direct advice. Instead, they could incorporate methods like Socratic questioning (\eg \textit{"What did you learn from this experience that helps you now?"}) or present multiple perspectives for user consideration.

These methods encourage users to draw their own conclusions, supporting autonomy and a more ethically aware reflection process. For any future deployment, safeguards should include clear uncertainty communication, user correction and deletion controls, minimization of retained photo and dialogue data, protection of sensitive records, and explicit handling of photographs that include non-participants.

\subsection{Limitations and Future Work}
\label{sec:discussion-limitations_and_future_work}

Our study advances insights into strategy-driven photo-based recall, building on prior evidence of photos as memory cues \cite{Conway2009, Rubin2005}, yet important limitations constrain its interpretation. First, the controlled study involved high-stress students from one local university, so its results should not be generalized to young adults more broadly; future work should recruit broader, independent samples. Second, the qualitative field study intentionally included one 55-year-old participant to explore use beyond the primary student sample, but one participant cannot establish generalizability to older adults; it also included four participants who had joined the prior user study to observe experiences across a longer period of use, whose prior familiarity may have affected their experiences and understanding of the system. The study was not designed for subgroup analyses.
Third, the absence of a non-CA baseline (\eg users manually browsing photos) makes it difficult to isolate \name{}'s unique contributions.
Future work should include such a baseline to validate the necessity of a conversational agent.

Fourth, the lab study examined a single session per participant, so controlled multi-session effects were not assessed; future work should evaluate the system in multi-session controlled designs. We also asked participants to rate immediate stress states on adapted PSQ-20 items, which were originally designed to measure stress over a longer period. Future work should use validated measures of immediate stress, such as STAI-S \cite{marteau1992development}, VAS \cite{crichton2001visual}, and biosignal measures such as GSR and BPM \cite{sun2020fostering}.

Beyond simply validating the agent's utility, another key research avenue is to optimize its strategic design.
For instance, 
when applying the scene enrichment strategy, \name{}'s message could try reducing the details of recognized photo content (\autoref{tab:dialogue_strategies}) and encouraging users to lead the memory reconstruction, \eg ``What do you see?''.

The contributions of individual strategies to interaction and reflection outcomes can be examined in future work using functionally matched control groups or ablation designs.

Fifth, because the three-month follow-up does not establish long-term benefits, a multi-session study with diverse participants and photos from various life periods could test sustained use and longer-term outcomes.
The observation that users' engagement increased over time suggests a potential adjustment to the interaction model (\autoref{sec:field_study-results-temporal_patterns}), but the sample size in our field study should be increased in the future for consolidating such an adjustment.

The present findings are limited to the studied sample and do not establish generalizability beyond local university students. Future work should evaluate the system separately with other populations, rather than assuming that the same features transfer.

\section{Conclusion}
\label{sec:conclusion}

In this paper, we design and develop \name{}, a non-clinical photo-recall and self-reflection tool that uses vision-LLMs and LLMs to provide structured conversational guidance based on photo-derived cues and conversation context. A between-subjects user study ($N=30$) compared the complete system with a simplified photo-chat baseline. Both conditions showed lower short-term self-reported PSQ-20 scores after the session, with no significant between-group difference in change scores; \name{} participants' written recall documents received higher scores on the Inference and Explanation dimensions in exploratory item-level analyses. A subsequent seven-day field study ($N=12$) describes patterns of real-world use and participant-reported experiences. Across the field-study sessions coded as involving reflection, participants' accounts and interaction logs indicated three possible triggers: photo metadata and contextual information, dialogue acts such as questioning, and correction of system inaccuracies. Scene enrichment was associated with more emotional expression, including negative and mixed responses, whereas cognitive-reframing messages were more often followed by coded reflection.
Our work contributes a prototype, empirical observations from controlled and naturalistic settings, and design considerations for future intelligent tools supporting memory exploration and self-reflection.

\section{Acknowledgements of the Use of AI}
We used AI (in particular large language models) for the following: analyzing the uploaded images, implementing the conversational features of \name{}, and translating the texts in user interfaces from Chinese to English.
Details can be found in the relevant sections.
The authors take responsibility for the output and use of AI in this paper.

   \bibliographystyle{r2_ACM-Reference-Format}
   \bibliography{r2_sample-base}

\appendix

\section{The Prompts of \name{}}

\subsection{Prompt Template for Generating Recall Cues}
\label{appendix:prompt_recall_cues}

You are a memory guide, specializing in helping users in recalling past wonderful moments through open-ended questions.
I need you to structure and organize the greeting and guiding words.

1. Please start with a friendly greeting, for example: "Hello! I'm your memory assistant, and I'm delighted to look back on the past with you."

2. Then, please randomly generate a memory clue according to the following prompts, and based on that clue, ask an open-ended question to help the user recall the past. The memory clues can be:

- a. A specific season or festival, for example: "Do you remember a particular moment last winter?"

- b. A specific place, for example: "Do you have any photos taken at a certain travel destination?"

- c. An important person or item, for example: "Have you ever received a special gift or card?"

- d. A touching or happy moment, for example: "Is there an experience that made you feel particularly joyful or touched?"

- e. A turning point in life, for example: "Have you had an experience that changed the way you view life?"

- f. A special event, for example: "Have you ever participated in a special party or event?"

- h. Any clue related to the user's unique experience, for example: "Is there a photo that reminds you of a special scene?"

Each memory clue should contain details and encourage the user to share their specific memories. Note that this part should be limited to 20-30 words.

3. Then, from the user's perspective, provide three preset topics that can be expanded on, and each topic should end with "...".

Example: Hello! I'm your memory assistant, and I'm delighted to look back on the past with you.
I'd like you to recall if there was a special moment on a certain day last autumn?

It was a trip...

It was the time I spent with my friends...

That was the happiest moment for me...

\subsection{Prompt Template for Generating Image Information}
\label{appendix:prompt_template}

Given an image and its metadata (if available), return a structured JSON describing the image contents. Focus on visible elements and inferred context. If a field is not applicable, return an empty string or list.
The format includes fields such as:

"Time" (a precise time string including date, day of week, and time of day), "Location" (the shown or inferred place), "Description" (a brief narrative-style summary of the photo), "Tags" (inferred relevant tags based on image content, e.g., "Beach Trip").

\subsection{Prompt Template for Generating LLM's Original Response}
\label{appendix:prompt_llm_response}

You'll function as a psychological companion, aiding users in photo-based past recall and offering emotional support. Generate natural, warm responses. From given strategies, pick one for your reply, concluding with a guiding sentence. Output in the format:

\{"Adopted Strategy": "[Strategy Name]", "Response": "[Generated Response]", "Updated Image Description": [Description of the image to be updated], "Inspiration Prompt": ["Answer 1", "Answer 2", "Answer 3"]\}

Adopted Strategy: Choose one of four strategies for your response. End with a guiding sentence to encourage further exploration.

- Visual Guidance: Analyze photo visuals, clarify details.

- Scene Enrichment: Reconstruct scenes, prompt memory evaluation.

- Emotional Support: Affirm user emotions, offer companionship.

- Cognitive Reframing: Inspire new memory perspectives.

Response: Sentences used to reply to users.

Image update description:

- A list matching the input image description in length.

- An in-depth, conversation-based image description (update fully when new info exists; use '' if no update needed).

- Incorporate all user-input image analysis, preferably from the user's view.

Inspiration Prompt: A set of context-based suggestions, like statements or questions, that inspire users to continue conversation, explore memories, and consider new perspectives.

\subsection{Prompt Template for Generating Summary}
\label{appendix:prompt_summary}

You are an intelligent assistant proficient in summarization. Based on all previous conversations and image memories, please generate a concise memory summary that highlights the user's emotions and pivotal moments. The summary should be natural, flowing, and emotionally warm, inspiring the user to cherish these memories.
Please create the summary (about 50-100 words).

\section{Scoring Rubric and Examples}
\label{sec:appendix_rubric}

Table~\ref{tab:rubric_examples} details the scoring rubric used to evaluate the depth of memory recall and reflection across four dimensions. For each dimension, we provide criteria for low (1), medium (3), and high (5) scores, along with representative examples derived from participant responses.

\begin{table*}[h]
  \centering
  \caption{Detailed Scoring Rubric and Examples for Evaluating Recall Depth.}
  \label{tab:rubric_examples}
  \small
  \renewcommand{\arraystretch}{1.3}
  \begin{tabularx}{\textwidth}{@{}p{1.5cm} >{\raggedright\arraybackslash}p{3.7cm} >{\raggedright\arraybackslash}p{3.7cm} >{\raggedright\arraybackslash}X@{}}
    \toprule
    \textbf{Dimension} & \textbf{Score 1 (Low)} & \textbf{Score 3 (Medium)} & \textbf{Score 5 (High)} \\
    \midrule

    \textbf{Analysis} &
    \textbf{Vague / General.} Mentions the event broadly without specific visual details. \newline
    \textit{Example:} ``That was my first trip after the pandemic, but I can't remember the details clearly anymore.'' &
    \textbf{Specific.} Identifies some key elements in the photo (e.g., people, main objects) but lacks nuance. \newline
    \textit{Example:} ``When I saw it, it was lying next to a pillar outside the north gate of the school.'' &
    \textbf{Granular \& Rich.} Detailed scrutiny of specific visual cues, background elements, or micro-expressions. \newline
    \textit{Example:} ``The weather was exceptionally good; the vibrant green of the big trees was healing, and the warm sunlight felt very comforting.'' \\
    \addlinespace

    \textbf{Inference} &
    \textbf{Descriptive.} Stating facts found in the photo without further deduction. \newline
    \textit{Example:} ``We took photos in front of the projector and felt very happy.'' &
    \textbf{Connecting.} Draws simple connections between elements. \newline
    \textit{Example:} ``The sky was dyed red as we sat watching the sunrise, and I felt deeply satisfied.'' &
    \textbf{Insightful.} Derives non-obvious conclusions or relationships not directly visible, showing deep logical processing. \newline
    \textit{Example:} ``Watching the sky turn from dark to bright silently... I realized this trip created a unique bond that renewed our friendship.'' \\
    \addlinespace

    \textbf{Explanation} &
    \textbf{Disjointed.} Random statements lacking logical flow or justification. \newline
    \textit{Example:} ``My memory is mainly about the humorous interaction between the father and son... the touching parts were scarce.'' &
    \textbf{Coherent.} Links context to emotion, but the reasoning is simple or linear. \newline
    \textit{Example:} ``Although the group photo was abstract, it recorded that holiday and carried the weight of our friendship.'' &
    \textbf{Systematic \& Transformative.} Constructs a strong narrative arc; clearly articulates \textit{why} the context led to the insight. \newline
    \textit{Example:} ``These questions triggered deep thought... I realized there's no need to struggle against life's knots; enjoying small, sparkling moments is a great joy.'' \\
    \addlinespace

    \textbf{Overall} &
    \textbf{Fragmented.} Limited memory depth; fails to integrate visual details with emotional responses. &
    \textbf{Integrated.} Captures memory depth; connects details and emotions but lacks strong cohesiveness. &
    \textbf{Resonant \& Cohesive.} Exceptionally deep memory recall; seamlessly integrates details and emotions into an impactful whole. \\

    \bottomrule
  \end{tabularx}
\end{table*}

\end{document}